\documentclass[
aps,
prx,
reprint,
superscriptaddress,
nofootinbib,
floatfix
]{revtex4-2}
\usepackage{amsmath}
\usepackage{tikz}
\usetikzlibrary{arrows}
\usetikzlibrary{decorations.pathmorphing}
\usepackage{graphicx} 
\usepackage{amssymb}
\usepackage{hyperref}
\usepackage{url}
\usepackage{subfigure}
\usepackage{bbm}
\usepackage{bm}
\usepackage{booktabs}
\usepackage{CJK}
\usepackage{cancel}
\usepackage{pgfplots}
\usetikzlibrary{intersections, pgfplots.fillbetween}

\allowdisplaybreaks[4]

\newcommand{\panel}[2]{%
  \begin{tikzpicture}[baseline=(current bounding box.center)]
    \node[inner sep=0] (img) {#2};
    \node[anchor=north west, xshift=4pt, yshift=-4pt,
          font=\normalfont\small] 
         at (img.north west) {#1};
  \end{tikzpicture}%
}

\newcommand{\sech}{\mathrm{sech} \,}

\newcounter{amgg}

\newcounter{zjp}

\newcounter{xl}

\begin{document}

\title{Non-Markovian Many-Body Quantum Chaos}

\author{Jie-ping Zheng ({\begin{CJK*}{UTF8}{gbsn}郑杰平\end{CJK*}})}
\email{jpzheng@sjtu.edu.cn}
\affiliation{Shanghai Center for Complex Physics, School of Physics and Astronomy, 
	Shanghai Jiao Tong University, Shanghai 200240, China
}

\author{Xianlong Liu ({\begin{CJK}{UTF8}{gbsn}刘显龙\end{CJK}})}
\email{xianlong\_liu@sjtu.edu.cn}
\affiliation{Shanghai Center for Complex Physics, School of Physics and Astronomy,
	Shanghai Jiao Tong University, Shanghai 200240, China
}

\author{Antonio M. Garc\'ia-Garc\'ia}
\email{amgg@sjtu.edu.cn}
\affiliation{Shanghai Center for Complex Physics, School of Physics and Astronomy,
	Shanghai Jiao Tong University, Shanghai 200240, China
}

\begin{abstract}
	A many-body quantum chaotic system minimally coupled to a Markovian bath experiences the suppression and eventual destruction of quantum chaos as the system-bath coupling $\mu$ increases. Here we study how correlations in the environment modify this picture. For that purpose, we compute the Lyapunov exponent $\lambda_L$, an early indicator of quantum chaos, in the Sachdev-Ye-Kitaev (SYK) model coupled to different non-Markovian baths characterized by the memory function $D(t)$. For a $D(t)$ that decays exponentially, and a sufficiently short decay time $1/\Lambda$, $\lambda_L$ follows closely the Markovian prediction. As $1/\Lambda$ increases, the Lyapunov exponent still decreases with $\mu$ but remains always positive. For $D(t)$ with power-law tails characterized by the exponent $\nu$, $\lambda_L$ becomes a non-monotonic function of the system-bath coupling for intermediate values of $1/\Lambda$. As $\nu$ increases, and therefore the bath memory effects are weaker, we observe re-entrant behavior in $\lambda_L$, namely, it vanishes, at a certain $\mu$ and then it becomes positive again at a larger $\mu$. In the combined limit of large $\mu$ and small $\Lambda$, with $\mu \Lambda \gg 1$, we show analytically that $\lambda_L$ reaches a saturation value that only depends on the SYK coupling and that the Green's function time dependence is oscillatory with a frequency that depends only on the bath parameters. Our results pave the way for engineering information scrambling in quantum chaotic systems coupled to an environment.

\end{abstract}


\maketitle

\section{Introduction}


Fast scrambling of quantum information, a hallmark of quantum chaos, is characterized by an exponential growth of quantum uncertainty \cite{Larkin1969,Sekino2008} that can be interpreted as the spreading of local excitations rendering the information encoded in these excitations irretrievable via local measurements \cite{Swingle2018,Garcia-Mata2023}. This chaotic feature together with the eigenstate thermalization hypothesis (ETH)
\cite{Deutsch1991,Srednicki1994,Srednicki1999,Kaufman2016,Rigol2008,Tasaki1998} is essential to understand the eventual thermalization of quantum chaotic many-body systems. Complementarily, the Bohigas-Giannoni-Schmit (BGS) conjecture \cite{Bohigas1984} links chaotic dynamics for long time scales of the order of the Heisenberg time to level statistics described by random matrix theory.


The study of quantum chaos has advanced significantly over the past decade, in part motivated by the holographic relation between the low-energy limit of the Sachdev-Ye-Kitaev (SYK) model \cite{Kitaev2015,Maldacena2016,Bohigas1971b,Sachdev1993,french1971}, $N$ Majorana fermions in zero spatial dimensions with random interactions of infinite range, and Jackiw-Teitelboim (JT) gravity \cite{teitelboim1983,jackiw1985,Mertens2023} near the boundary. In these limits,  both models are governed by the same Schwarzian action. Another distinct feature of quantum chaos, which can be tested in a gravity context, is a short scrambling time \cite{Sekino2008}
and the exponential growth of out-of-time-order correlators (OTOCs) \cite{Polchinski2015} around that scrambling time.
Specifically, the exponential growth rate of the OTOCs in JT gravity, defined as the Lyapunov exponent $\lambda_L$, saturates a universal bound on chaos $\lambda_L=2\pi/\beta$ \cite{Maldacena2016b}, a feature also observed in the low temperature limit of the SYK model \cite{Kitaev2015,Maldacena2016,Jensen2016,Sachdev1993,Sachdev2015}.
This rapid growth transitions into an exponential decay governed by the Ruelle-Pollicott resonances \cite{Polchinski2015,Bagrets2017} towards a saturation value whose gravity analogues are the quasi-normal modes of a black hole describing its relaxation to equilibrium after a small perturbation. Beyond these two semiclassical regimes, for $\log N < t \lesssim N$, quantum effects drive a crossover from the mentioned exponential saturation to a power-law decay, as predicted by the Schwarzian theory \cite{Mertens2023}. For long times, exponential in $N$ so of the order of the Heisenberg time, resolution of discrete levels is possible and level statistics follow from RMT for both short-range \cite{Garcia2016,Garcia2017} correlators such as the level spacing distribution and long range correlators such as the spectral form factor (SFF) \cite{Cotler2017}, or its Fourier transform the number variance \cite{Garcia2016}. The former experience in these long time scale  a dip, followed by a ramp and finally a plateau at the Heisenberg time. We refer 
to Ref.~\cite{Garcia2026} for a full description of the time scales in the OTOC dynamics.

Coupling the SYK model to an external environment renders the dynamics dissipative, potentially impeding information spreading. Indeed, Ref.~\cite{Garcia2024} showed that OTOC growth is suppressed and eventually destroyed ($\lambda_L \leq 0$) by a Markovian environment characterized by jump operators linear in the Majoranas. This so-called Lindbladian SYK model \cite{Sa2022,Kulkarni2022,Kawabata2023,Garcia2023,Zheng2026} drives any initial density matrix toward an infinite-temperature steady state at late times. Physically, it describes continuous weak measurements \cite{Barchielli1991,Gisin1992,Wiseman1993,Wiseman2009} that erase initial information while extracting information about the state. Furthermore, studies of operator size \cite{Srivatsa2024,Liu2024} corroborate this suppression, showing that stronger coupling inhibits operator growth.

Beyond the Markovian environment, several works \cite{Chen2017,Zhang2019,Almheiri2024} have provided microscopic models to study quantum chaos in the presence of a non-Markovian external bath. These models are constructed by coupling a small SYK model (the system) to a larger one (the bath), where the bath is maintained at a fixed temperature and treated as unperturbed by backreaction from the system. Such setups exhibit behavior similar to that observed in Markovian baths: quantum chaos is gradually suppressed as the coupling strength increases. Notably, for interactions involving Majorana fermions and multiple baths composed by Majoranas as well, quantum chaos can be completely suppressed at a sufficiently large but finite coupling strength \cite{Zhang2019} exactly like in the Markovian limit \cite{Garcia2024}. However, other system-bath couplings only weaken the chaotic features \cite{Chen2017} but the Lyapunov exponent is always positive. A more recent work \cite{Liu2026}, studying the combined effect of Markovian and non-Markovian (SYK-type) baths on quantum chaos, revealed a more nuanced picture: though the overall effect of dissipation is to suppress quantum chaos, the non-Markovian bath can slow down the suppression caused by the Markovian one. 
Additionally, Ref.~\cite{Almeida2026} studied the approach to equilibrium of an SYK model coupled to a bath with Markovian and non-Markovian components by computing the decay of Green's functions rather than quantum chaotic features.

Despite these developments, a more systematic understanding of the impact of a non-Markovian bath on quantum chaotic dynamics as a function of the precise form of the bath memory effects is still missing. In this work, we address this question by investigating the chaotic dynamics of an SYK model coupled to a bath described by a memory kernel $D(t)$. We study different types of memory kernels: exponential, oscillatory power-law, Lorentz-type, and generalized Lorentz type with a varying power-law exponent. We focus on the calculation of the Lyapunov exponent $\lambda_L$, which is a reliable indicator of quantum chaos, in a SYK model coupled to the mentioned non-Markovian baths. Most of these so-called kernels \cite{BreuerPetruccione2007} depend on an additional parameter $\Lambda$ that controls the time scale at which the asymptotic decay occurs. In the limit $\Lambda \to \infty$, all of the considered baths approach the Markovian limit, characterized by $D(t) \rightarrow \delta(t)$.

The Lyapunov exponent $\lambda_L$ is obtained from the solution of the ladder equations \cite{Maldacena2016} which requires the previous computation of the Green's function by solving the Schwinger-Dyson equations \cite{Maldacena2016,Kitaev2015}. We explore the fate of quantum chaos as the system-bath coupling and the bath memory are varied, and in particular how the non-Markovian memory protects chaotic dynamics.
  
The paper is organized as follows.  
In Sec.~\ref{sec:model}, we set up the SYK model coupled to a non-Markovian bath, introduce different types of memory kernels, and present the computational methods of the Green's function and the Lyapunov exponent. Sec.~\ref{sec:chaos} presents the numerical results for the Lyapunov exponent and Sec.~\ref{sec:analytic_large_mu} derives an analytic solution in the strong-coupling limit. Sec.~\ref{sec:conclusion} summarizes our findings and concludes the paper.

\section{SYK model coupled to a non-Markovian bath}\label{sec:model} 

We work with the SYK model \cite{Kitaev2015}, whose Hamiltonian is given by 
\begin{align}
H = \sum_{i<j<k<l}^N J_{ijkl} \chi_i \chi_j \chi_k \chi_l \label{eq:syk} ,
\end{align}
where $\chi_i$ represent $N$ Majoranas with anti-commutation relations $\{\chi_i,\chi_j\}=\delta_{ij}$. The couplings $J_{ijkl}$ are Gaussian random variables, with zero mean and variance $\langle J_{ijkl}^2 \rangle = 3! J^2/N^3 $.   
This system is coupled to a non-Markovian environment through the interaction \cite{Almeida2026}
\begin{align}
H_I = i \sqrt{\mu} \sum_{i=1}^{N} \sum_{\alpha=1}^{M} V_{i,\alpha} \chi_i \psi_{\alpha} , 
\label{eq:nmbath}
\end{align}
where $\psi_{\alpha}$ represent Majoranas in the bath. The random couplings $V_{i,\alpha}$ obey Gaussian distribution with mean $\langle V_{i,\alpha} \rangle = 0$ and variance $\langle V_{i,\alpha}^2 \rangle = \frac{1}{M}$. The particle number $M$ of the bath is assumed to be much larger than particle number $N$ of the SYK system, i.e., $M\gg N$, such that the backreaction of the system on the bath is negligible. The environment therefore remains close to equilibrium, whose dynamics is approximately independent of the SYK system.  

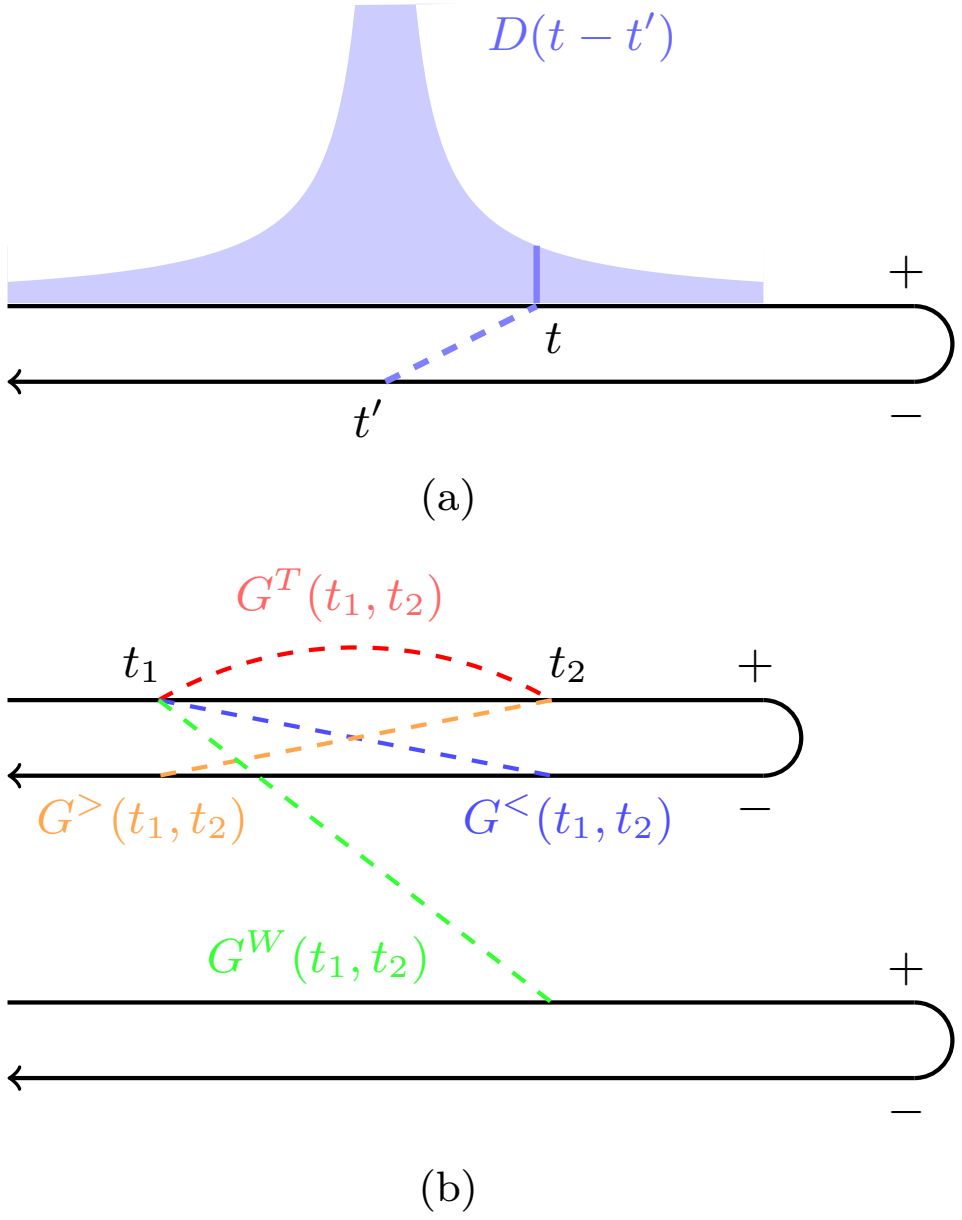
\begin{figure}[t!]
\subfigure[]{
\begin{tikzpicture}[scale=1]
\draw[thick] (0,0) -- (6,0) node()[left]{}; 
\draw[thick] (6,0) arc(90:-90:.25);
\draw[thick,->] (6,-.5) -- (0,-.5) node()[left]{}; 
\draw[very thick,dashed,color=blue!50] (2.5,-0.5) -- (3.5,0) node()[left]{}; 
\fill[color=blue!20] 
	plot[domain=2.7:5,samples=100] (\x,{.4/(\x-2.5)}) -- (5,0.4) -- (5,0.02) -- (0,0.02) -- (0,0.4) 
	-- plot[domain=0:2.3,samples=100] (\x,{-.4/(\x-2.5)}) -- (3,2.0); 
\draw[very thick,color=blue!50] (3.5,0.02) -- (3.5,0.4) node()[left]{}; 
\node[anchor=north] at (3.5,0) {$~~t$};
\node[anchor=north] at (2.5,-0.5) {$t'~~$};
\node[anchor=south,color=blue!60] at (3.8,1.5) {$D(t-t')$};
\node[anchor=south] at (6,0) {$+~$};
\node[anchor=north] at (6,-0.5) {$-~$};
\end{tikzpicture}}
\subfigure[]{
\begin{tikzpicture}[scale=1]
\draw[thick] (0,0) -- (6,0) node()[left]{}; 
\draw[thick] (6,0) arc(90:-90:.25);
\draw[thick,->] (6,-.5) -- (0,-.5) node()[left]{}; 
\node[anchor=south] at (6,0) {$+~$};
\node[anchor=north] at (6,-0.5) {$-~$};
\draw[thick] (0,2.0) -- (5,2.0) node()[left]{}; 
\draw[thick] (5,2.0) arc(90:-90:.25);
\draw[thick,->] (5,1.5) -- (0,1.5) node()[left]{}; 
\node[anchor=south] at (5,2) {$+~$};
\node[anchor=north] at (5,1.5) {$-~$};
\draw[thick,dashed,color=red] (1,2) arc(120:60:2.6) node()[above]{};
\node[anchor=south] at (3.6,2) {$~~t_2$}; 
\node[anchor=south] at (1,2) {$t_1~~$};
\node[anchor=south,color=red!60] at (2.2,2.4) {$G^T(t_1,t_2)$}; 
\draw[thick,dashed,color=blue!70] (1,2) -- (3.6,1.5) node()[below]{$~~G^<(t_1,t_2)$}; 
\draw[thick,dashed,color=orange!70] (3.6,2) -- (1,1.5) node()[below]{$G^>(t_1,t_2)~~$}; 
\draw[thick,dashed,color=green!80] (1,2) -- (3.6,0) node()[above]{$G^W(t_1,t_2)\hspace{9.5em}$}; 
\end{tikzpicture}}
\caption{(a) Keldysh contour used to compute Green's function where $+$ $(-)$ stands for forward (backward) in time. The light blue shade illustrates the strength of the memory kernel $D(t-t')$, whose long tails induce strong non-Markovian effects. (b) Keldysh contour used to compute OTOC. Here, $G^>$, $G^<$ and $G^W$ denote different kinds of two-point functions depending on the time arguments of the bilocal operators $\chi_i(t_1)\chi_i(t_2)$ located on the contour.}
\label{fig:Keldysh_contour}
\end{figure}

The single-particle dynamics of the open system is described by two-point Green's functions, and the quantum chaotic dynamics is characterized by OTOC, which is a four-point function whose time arguments are arranged in an out-of-time-ordered manner. The Green's function and the OTOC can be computed through the path integral $\int\!\! D\psi D\chi e^{i S_{tot}}$. Denoting the Hamiltonian of the bath as $H_b$, the entire action is $S_{tot} = S_s + S_b + S_I$, with
\begin{align}
S_s =& \int_C \biggl(\frac{1}{2}i\sum_i\chi_i\partial \chi_i - H \biggr) dz, \qquad\\ 
S_b =& \int_C \biggl(\frac{1}{2}i\sum_i\psi_i\partial \psi_i - H_b \biggr) dz, \qquad\\
S_I =&  \int_C -H_I dz ,
\end{align}
where $C$ denotes Keldysh contour illustrated in Fig.~\ref{fig:Keldysh_contour}. After averaging over the random coupling $V_{i,\alpha}$ and noting the dynamics of the bath is decoupled from the SYK system due to $M\gg N$, which allows the approximation of the bilocal field $\psi_i(z_1)\psi_i(z_2)$ by two-point correlator $D(z_1,z_2)$, the action with respect to system fermions $\chi_i$ becomes
\begin{align}
S[\chi] = & \int_C dz \biggl[\frac{1}{2}i\sum_i\chi_i\partial \chi_i -  \sum_{ i<j<k<l} J_{ijkl} \chi_i \chi_j \chi_k \chi_l \biggr] \notag \\ & - \frac{\mu}{2}\iint_C dz_1 dz_2  D(z_1,z_2) \sum_i \chi_i(z_1) \chi_i(z_2).
\label{eq:action_2pt}
\end{align}
Here $D(z_1,z_2)$ denotes the correlator of the particles in the bath, defined by    
\begin{align}
D(z_1,z_2) = \frac{1}{M}\sum_{i=1}^{M} \langle \psi_i(z_1)\psi_i(z_2) \rangle \, .
\end{align}
Unlike previous studies \cite{Chen2017,Zhang2019,Almheiri2024}, where the bath's propagator $D(z_1,z_2)$ is determined by another SYK model in the limit in which the dynamics of the system does not affect the bath, we specify the form of $D(z_1,z_2)$ without explicitly assuming a microscopic model for the bath. If $D(z_1,z_2)$ is proportional to a Dirac delta function, i.e. $D(z_1, z_2) \propto \delta_{C}(z_1 - z_2)$, it describes a Markovian environment, and the system dynamics is governed by the Lindbladian SYK model \cite{Sa2022,Kulkarni2022,Kawabata2023,Garcia2023}. This work studies other types of baths characterized for instance by a $D(z_1,z_2)$ that exhibits power-law decay, with the goal of investigating how these bath memory effects influence quantum chaos. 
In order to compare different non-Markovian baths, we absorb the overall spectral weight of the microscopic bath correlator into the system-bath coupling and normalize the resulting kernel such that $D(\omega = 0) = 1$ in frequency space. 
We recall that Ref.~\cite{Almeida2026} investigated recently similar power-law decaying baths, together with a Markovian component, but its study was restricted to two-point Green's functions rather than quantum chaotic properties.  

The Keldysh contour comprises four segments arranged in two pairs: each pair consists of a forward ($+$) and a backward ($-$) branch, as shown in Fig.~\ref{fig:Keldysh_contour}(b). Accordingly, the Green's function $G(z_1,z_2)$ within each pair can be written as   
\begin{align}
G^{ab}(t_1,t_2) &= -\frac{i }{N}\sum_i \langle \chi_i^{a}(t_1)\chi_i^b(t_2) \rangle 
\label{eq:Green_function_def}
\end{align}
with $a,b=\pm$. The different index combinations of $G^{ab}$ correspond to the time-ordered ($G^T$), anti-time-ordered ($G^{\tilde{T}}$), greater ($G^>$), and lesser ($G^<$) Green's functions: 
\begin{align}
G^T &= G^{++}, & G^{\tilde{T}} &= G^{--}, \notag \\*
G^{>} &= G^{-+}, & G^{<} &= G^{+-}.
\label{eq:Gab}
\end{align}
In addition, the component of $G(z_1,z_2)$ whose arguments $z_1$ and $z_2$ are located on different pairs of branches is denoted as the Wightman function $G^W(t_1,t_2)$. The indices $a$, $b$ in $G^W_{ab}$ are suppressed since all four components are equal.

We study the dynamics in the large-$N$ limit. By performing an average over the random coupling $J_{ijkl}$ on $\int\! D\chi \, e^{iS[\chi]}$, introducing bilocal fields $G^{ab}(t,t')$ through a Lagrange multiplier $\Sigma^{ab}(t,t')$, and then integrating out the fermionic field $\chi_i$, we obtain an effective action
\begin{align}
i S_{eff} = \, & \frac{N}{2}\ln \det\begin{pmatrix}
\partial + i\Sigma^{++} & -i\Sigma^{+-} \\
-i\Sigma^{-+} & -\partial + i\Sigma^{--}
\end{pmatrix} \notag \\*
& - \frac{N}{2}\frac{J^2}{4}\iint s_{ab}(i G^{ab}(t,t'))^4 dt dt' \notag \\*
& - \frac{N}{2}\iint s_{ab}\Sigma^{ab}(t, t')G^{ab}(t, t') dt dt' \notag \\*
& + \frac{N}{2}\mu\iint s_{ab}D^{ab}(t,t')G^{ab}(t,t') dt dt' ,
\label{eq:action_eff}
\end{align}
where $s_{++}=s_{--}=1$, $s_{+-}=s_{-+}=-1$ due to the choice of direction in the integral Eq.~\eqref{eq:action_2pt} along the Keldysh contour. In the large-$N$ limit, the on-shell $G^{ab}(t,t')$ is the Green's function defined in Eq.~\eqref{eq:Green_function_def} and $\Sigma^{ab}(t,t')$ is known as the self-energy describing contributions both from the SYK model and the system-bath interaction. 
The Schwinger-Dyson (SD) equations are derived from the effective action Eq.~\eqref{eq:action_eff} via variation with respect to $\Sigma$, which give rise to     
\begin{align}
-\partial_1 G^{T} -i\Sigma^{T}*G^{T} +i\Sigma^{<}*G^{>} &= i\delta, \notag \\*
-\partial_1 G^{<} -i\Sigma^{T}*G^{<} +i\Sigma^{<}*G^{\tilde{T}} &= 0, \notag \\*
+\partial_1 G^{>} -i\Sigma^{\tilde{T}}*G^{>} +i\Sigma^{>}*G^{T} &= 0, \notag \\*
+\partial_1 G^{\tilde{T}} -i\Sigma^{\tilde{T}}*G^{\tilde{T}} +i\Sigma^{>}*G^{<} &= i\delta ,
\label{eq:sd_gf}
\end{align}
where `$*$' denotes convolution and $\delta \equiv \delta(t_1 - t_2)$. Here, the greater Green's function $G^>$ and the lesser Green's function $G^<$ are related via $G^>(t,t')=-G^<(t',t)$. The time-ordered and anti-time-ordered Green's functions satisfy $G^T(t,t')=\theta(t-t')G^>(t,t')+\theta(t'-t)G^<(t,t')$ and $G^{\tilde{T}}(t,t')=\theta(t-t')G^<(t,t')+\theta(t'-t)G^>(t,t')$, respectively. Furthermore, the retarded Green's function is defined in terms of $G^>$ and $G^<$ as $G^R = \theta(t)(G^>(t) - G^<(t))$. 

Moreover, the self-energy is alternatively obtained from variation with respect to $G$, giving 
\begin{align}
\Sigma^{>}(t,t') =  - J^2  G^{>}(t,t')^3 + \mu D^{>}(t,t'). 
\label{eq:sd_sg} 
\end{align}
The functions $\Sigma^>$ and $D^>$ are bilocal functions on the Keldysh contour, defined in the same way as $G^>$ in Eq.~\eqref{eq:Gab}.  Correspondingly, $\Sigma^R$ and $D^R$ are defined analogously to $G^R$. 

The self-energy $\Sigma^>$ contains two distinct contributions: the term $-J^2  G^{>}(t,t')^3$ from the SYK interactions and the term $\mu D^{>}(t,t')$ from the coupling to the bath. The greater bath correlator $D^>$ satisfies the fermionic fluctuation-dissipation relation $D^>(\omega) = -i(1-n_F(\omega))D(\omega)$ in frequency space, where $D(\omega)$ is the bath spectral function and Fermi-Dirac distribution function $n_F(\omega)=1/(1 + e^{\beta \omega})$. For the Lindbladian SYK model, the Markovian feature of the bath means it has no memory \cite{Sa2022,Kulkarni2022,Kawabata2023,Garcia2023,Garcia2024}, namely, $D(t)=\delta(t)$ or  $D(\omega=0)=1$ in Fourier space. Similar features are expected when the bath correlation time is much shorter than the shortest dynamical time scale of the system. At infinite bath temperature ($\beta=0$), the Fermi function reduces to $n_F(\omega)=\frac{1}{2}$, and the greater correlator becomes time-local as well: $D^>(t) = -\frac{i}{2}\delta(t)$. This work focuses on the case of $\beta=0$.

However, if the bath correlation time is comparable to or longer than the system's smallest dynamical time scale, the bath becomes non-Markovian, i.e., the memory kernel $D(t)$ has correlations beyond this smallest scale which will deviate the dynamics from Markovian limit corresponding to $D(t)=\delta(t)$. The evolution of the system then depends not only on its instantaneous state but also on its history. In detail, we first consider a kernel with an exponential tail as $D(t)=\frac{\Lambda}{2}e^{-\Lambda|t|}$, where the parameter $\Lambda$ controls the inverse memory timescale. We next consider two oscillating kernels $D(t)$ with distinct power-law envelopes: the sinc-type kernel $D(t) = \frac{\sin \Lambda t}{\pi t}$ and the Fej\'er-type kernel $D(t) = \frac{\sin^2 \Lambda t}{\pi\Lambda t^2}$, respectively. All these kernels $D(t)$ converge to the Dirac delta function in the limit $\Lambda\to\infty$, but they exhibit significant memory effects when $\Lambda$ is small. Furthermore, we also consider a Lorentz-type memory kernel $D(t)=\frac{\Gamma(\frac{\nu}{2}+\frac{1}{2})\Lambda}{\sqrt{\pi}\Gamma(\frac{\nu}{2})} (1+\Lambda^2 t^2)^{-\frac{\nu}{2}-\frac{1}{2}}$, which contains a new parameter $\nu > 0$ to tune the power-law decay exponents of the tails. This kernel reduces to a Dirac delta function in the large-$\Lambda$ limit for fixed $\nu>0$, but the convergence is increasingly slow when $\nu\to 0$. 

\begin{table*}[t]
\centering
\caption{Bath memory kernels in the time and frequency domains.
All kernels satisfy $D(\omega=0)=1$ and approach
$D(t)=\delta(t)$ in the limit $\Lambda\to\infty$.}
\label{tab:bath_kernels}
\renewcommand{\arraystretch}{1} 
\begin{tabular}{lll}
\toprule
Name & Time domain $D(t)$ & Frequency domain $D(\omega)$ \\
\midrule
Exponential
& $\displaystyle \frac{\Lambda}{2}e^{-\Lambda|t|}$
& $\displaystyle \frac{\Lambda^2}{\Lambda^2+\omega^2}$ \\
\addlinespace[10pt]
Sinc
& $\displaystyle \frac{\sin(\Lambda t)}{\pi t}$
& $\displaystyle \theta(\Lambda-|\omega|)$ \\
\addlinespace[10pt]
Fej\'er
& $\displaystyle \frac{\sin^2(\Lambda t)}{\pi\Lambda t^2}$
& $\displaystyle \left(1-\frac{|\omega|}{2\Lambda}\right)
  \theta(2\Lambda-|\omega|)$ \\
\addlinespace[10pt]
Lorentz-type
& $\displaystyle \frac{\Lambda}{\pi(1+\Lambda^2t^2)}$
& $\displaystyle e^{-|\omega|/\Lambda}$ \\
\addlinespace[10pt]
Generalized Lorentz-type
& $\displaystyle
  \frac{\Gamma\left(\frac{\nu+1}{2}\right)\Lambda}
       {\sqrt{\pi}\Gamma\left(\frac{\nu}{2}\right)}
  (1+\Lambda^2t^2)^{-\frac{\nu+1}{2}}$
& $\displaystyle
  \frac{2}{\Gamma\left(\frac{\nu}{2}\right)}
  \left(\frac{|\omega|}{2\Lambda}\right)^{\nu/2}
  K_{\nu/2}\left(\frac{|\omega|}{\Lambda}\right)$ \\
\bottomrule
\end{tabular}
\end{table*}

 When the memory kernel $D(t)$ is specified, the Green's functions can be obtained by solving the SD equations \eqref{eq:sd_gf} and \eqref{eq:sd_sg}. During dissipative relaxation, an open system is generally out of equilibrium, and its Green's functions depend separately on $t_1$ and $t_2$, rather than only on their difference. At late times, however, provided that the system approaches a time-independent steady state, time-translation invariance is restored, so that $G^>(t_1,t_2)=G^>(t_1 - t_2)$. In this work, we focus on the steady-state regime and solve the SD equations by assuming time-translation invariance, avoiding the need to solve the two-time Kadanoff-Baym equations in the relaxation regime.
For the memory kernels $D(t)$ with long-time power-law tails considered here, the Green's function $G^>(t)$ also exhibits power-law decays, consistent with the observation in Ref.~\cite{Almeida2026} for a related model with a power-law memory kernel. By contrast, the exponential memory kernel yields a much faster, approximately exponential decay of $G^>(t)$, consistent with its short bath correlation time.

Once the Green's function is obtained, we can gain information about quantum chaos in the system. In detail, before the Ehrenfest time, the OTOC, defined as 
\begin{align}
F(t_1,t_2) = \frac{1}{N(N-1)} \sum_{i\neq j}\langle \chi_i(t_1)\chi_j(0)\chi_i(t_2)\chi_j(0)  \rangle , 
\end{align}
can be determined by the obtained Green's function through solving the ladder equation \cite{Maldacena2016,Garcia2018} 
\begin{align}
F(t_1,t_2) = \iint dt_3 dt_4 K(t_1,t_2;t_3,t_4) F(t_3,t_4) .
\end{align}
Here, the kernel function is given by
\begin{align}
K(t_1,t_2; t_3,t_4) = 3J^2 G^R(t_1 - t_3) G^R(t_2 - t_4) G^W(t_3 -t_4)^2 .
\end{align}
This kernel function $K(t_1,t_2; t_3,t_4)$ is derived from the quadratic term $(\delta G)^2$ in the expansion of the effective action around the saddle point, within the Keldysh path-integral formalism \cite{Nosaka2021}. By solving the ladder equation, we can obtain the Lyapunov exponent, defined as the exponential growth rate of the OTOC, which serves as a diagnostic of quantum chaos in the system.

In order to solve this equation, we introduce an ansatz $F(t_1,t_2) = e^{\lambda_L(t_1 +t_2)/2} f(t_1 -t_2)$. As a result, the ladder equation becomes 
\begin{align}
f(t) & = 3J^2\iint \tilde{G}^R(t - t') \tilde{G}^R(t'') G^>(t' - t'')^2 f(t' - t'') dt' dt'' \notag\\
& = 3J^2 \left[ \tilde{G}^R * \Bigl[\bigl(G^>\bigr)^2 f\Bigr] * \bigl(-\tilde{G}^A\bigr) \right](t) ,
\end{align}
where ``$*$" denotes convolution and $\tilde{G}^R(t) = e^{-\frac{\lambda_L}{2} t} G^R(t)$ and $\tilde{G}^A(t) = e^{\frac{\lambda_L}{2} t} G^A(t)$, satisfying the symmetries $G^R(t)=-G^A(-t)$ in real space and $G^R(\omega)=-G^A(-\omega)$ in frequency  space.

The Fourier transform of $f(t)$ gives
\begin{align}
f(\omega) 
= 3J^2 \tilde{G}^R(\omega)\tilde{G}^R(-\omega) [(G^>)^2 f](\omega) ,
\label{eq:ladder_fw}
\end{align}
where we have used $-\tilde{G}^A(\omega)=\tilde{G}^R(-\omega)$. This is an eigenvalue equation: a nontrivial solution $f(\omega)$ exists only for a specific value of $\lambda _L$. Numerically, for any given $\lambda_L$, repeated application of the RHS converges to $f(\omega)$ up to an overall multiplier, and $\lambda_L$ is determined by a bisection search such that this constant equals unity.

\section{Lyapunov exponents for different \texorpdfstring{$D(t)$}{D(t)} }\label{sec:chaos}
In this section, we present results for the Lyapunov exponent $\lambda_L$, obtained from the procedure explained earlier, for different $D(t)$ describing bath memory effects. Throughout this paper, we set $J=1$ in the numerical calculations. 

\begin{figure}[htbp]
\centering
	\subfigure[]{\includegraphics[scale=.55]{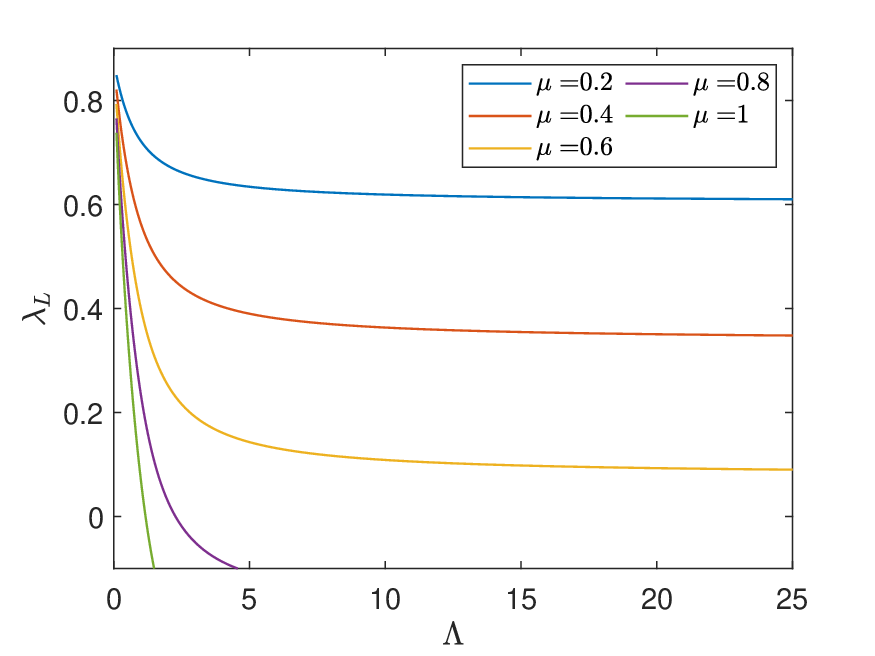}}
	\subfigure[]{\includegraphics[scale=.55]{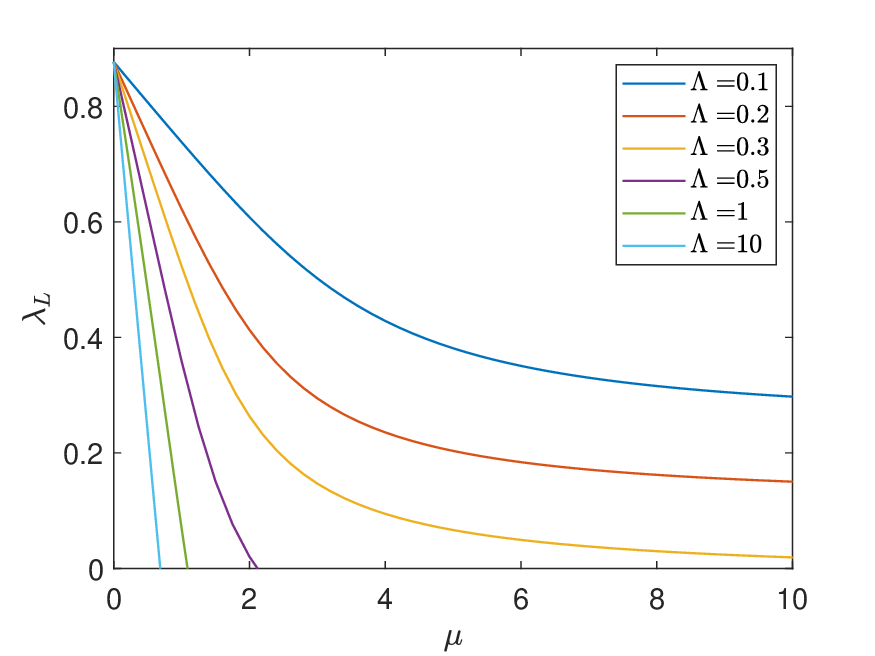}}

\caption{Lyapunov exponent $\lambda_L$ for the exponential memory kernel $D(t)=\frac{\Lambda}{2}e^{-\Lambda|t|}$, with SYK coupling $J=1$. (a) $\lambda_L$ as a function of $\Lambda$ for various $\mu$. For $\mu<\mu_c\simeq0.69$, $\lambda_L$ saturates to a finite positive value in the large-$\Lambda$ limit, whereas for $\mu>\mu_c$ it vanishes, signaling the complete suppression of quantum chaos as the kernel approaches a delta function.
(b) $\lambda_L$ as a function of $\mu$ for various $\Lambda$. For $\Lambda<\Lambda_c\simeq0.29$, $\lambda_L$ remains finite even in the large-$\mu$ limit, in contrast to the Markovian case (large $\Lambda$), where $\lambda_L$ vanishes at sufficiently large $\mu$.}

\label{fig:lypLa_ldls_beta_0_exp}
\end{figure}

Results depicted in Fig.~\ref{fig:lypLa_ldls_beta_0_exp} illustrate the dependence of $\lambda_L$ on $\Lambda$ and $\mu$ for the memory kernel $D(t)=\frac{\Lambda}{2}e^{-\Lambda|t|}$. In (a), we plot $\lambda_L$ versus $\Lambda$ for various $\mu$. We observe that $\lambda_L$ decreases as $\Lambda$ increases, which implies that quantum chaos is gradually suppressed when the memory kernel approaches a delta function. In other words, stronger memory effects, which enhance non-Markovianity, mitigate the suppression of quantum chaos by the environment. Notably, when $\mu\lesssim 0.69$, $\lambda_L$ decreases and saturates to a finite positive value in the large-$\Lambda$ limit. The critical value $\mu_c=0.69$ is determined by fitting the large-$\Lambda$ regime of $\lambda_L(\Lambda)$ to the function $y=a \Lambda^{-b} +c$ and determining the root $\mu_c$ of $c(\mu_c)=0$. For $\mu>\mu_c$, the value of $\lambda_L$ becomes negative at sufficiently large $\Lambda$. A defining feature of many-body quantum chaos is $\lambda_L > 0$. Therefore, a non-positive $\lambda_L$ ($\lambda_L \leq 0$) indicates that the system dynamics is no longer quantum chaotic. 


The dependence of $\lambda_L$ on $\Lambda$ for small $\mu$ is depicted in Fig.~\ref{fig:lypLa_ldls_beta_0_exp}(a) while in  Fig.~\ref{fig:lypLa_ldls_beta_0_exp}(b) we present results of $\lambda_L$ as a function of $\mu$ for several fixed values of $0.1 \leq \Lambda \leq 10$. We observe that $\lambda_L$ decreases monotonically with increasing $\mu$. For large $\Lambda$  (e.g., $\Lambda=10$), the behavior of $\lambda_L(\mu)$ is consistent with that of a Markovian environment: $\lambda_L$ vanishes at sufficiently large $\mu$. In contrast, for small $\Lambda$ (e.g., $\Lambda = 0.1$), $\lambda_L$ saturates to a finite positive value in the large-$\mu$ limit. There exists a critical value $\Lambda_c=0.29$ below which $\lambda_L$ saturates to a positive value for all $\mu$. The Lyapunov exponent $\lambda_L$ increases as $\Lambda$ decreases. For sufficiently small $\Lambda$, it remains positive even as $\mu \rightarrow \infty$, bath memory thus prevents the complete suppression of chaos in this regime.



\begin{figure}[htbp]
\centering
	\subfigure[]{\includegraphics[scale=.55]{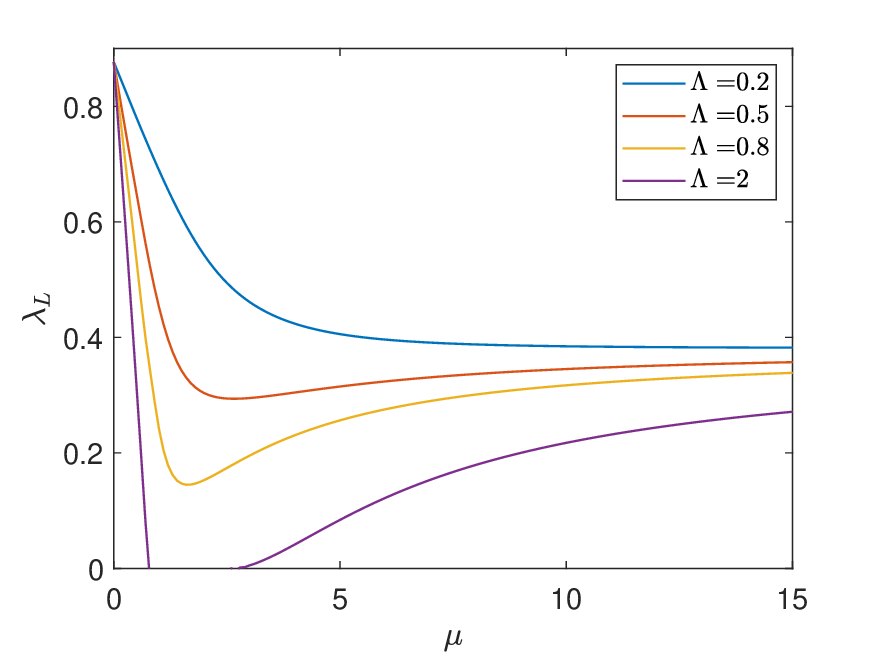}}
	\subfigure[]{\includegraphics[scale=.55]{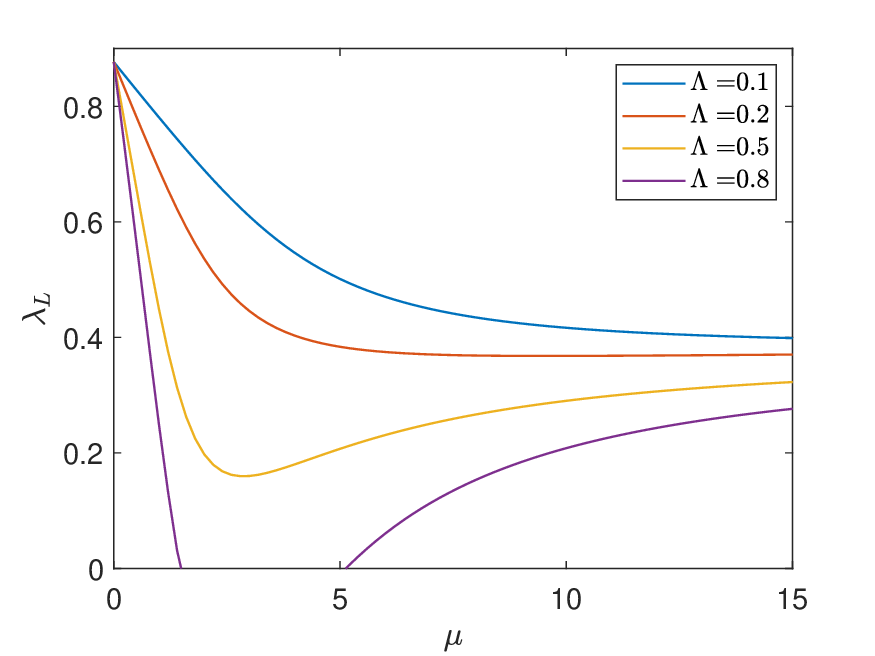}}
\caption{$\lambda_L$ as a function of $\mu$ for various $\Lambda$, corresponding to two different memory kernels: (a) $D(t)=\frac{\sin(\Lambda t)}{\pi t}$ and (b) $D(t) = \frac{\sin^2 (\Lambda t)}{\pi\Lambda t^2}$. The curves exhibit non-monotonic behavior for sufficiently large $\Lambda$ but far away from the Markovian limit. For these $\Lambda$, the minimum of $\lambda_L$ drops below zero, signaling re-entrance of quantum chaos: quantum chaos is fully suppressed in an intermediate-$\mu$ window but recovers to positive values at a sufficiently large $\mu$. Furthermore, comparing (a) and (b), the curves $\lambda_L(\mu)$ develop deeper downward dips for $D(t) = \frac{\sin^2 (\Lambda t)}{\pi\Lambda t^2}$ than for $D(t)=\frac{\sin(\Lambda t)}{\pi t}$.
}
\label{fig:lypld_Lals_beta_0_sin0_sin0sq}
\end{figure}

\begin{figure}[htbp]
\centering
	\includegraphics[scale=.55]{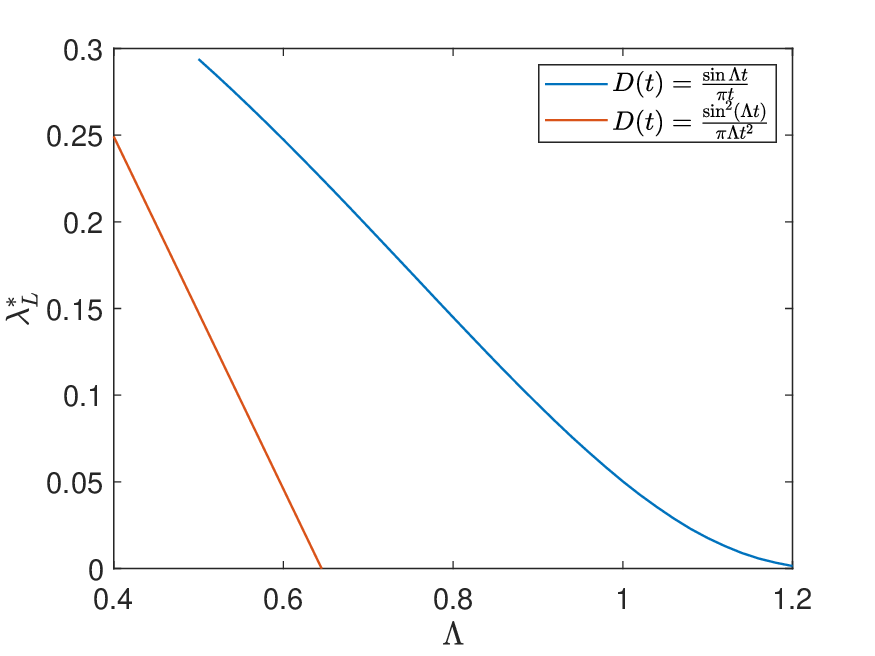}
\caption{The minimum $\lambda_L^*$ of the curve $\lambda_L(\mu)$ as a function of $\Lambda$ for two models: $D(t)=\frac{\sin(\Lambda t)}{\pi t}$ (blue line) and $D(t) = \frac{\sin^2 (\Lambda t)}{\pi\Lambda t^2}$ (orange line). Within the overlapping range of $\Lambda$, the latter model, with a faster decay, large $\nu$, of bath correlations, exhibits a minimum at lower values of $\Lambda$ which is consistent with the fact that a faster decay leads to weaker memory effects and therefore to a stronger suppression of quantum chaos. 
}
\label{fig:lyp_min_beta_0_sin0_sin0sq}
\end{figure}

Results for the memory kernels $D(t) = \frac{\sin (\Lambda t)}{\pi t}$ and $D(t) = \frac{\sin^2 (\Lambda t)}{\pi\Lambda t^2}$ are depicted in Fig.~\ref{fig:lypld_Lals_beta_0_sin0_sin0sq} and Fig.~\ref{fig:lyp_min_beta_0_sin0_sin0sq}. Both kernels converge to the Dirac delta function in the large-$\Lambda$ limit, similar to the exponential kernel, despite exhibiting power-law tails at late times. However, as illustrated in Fig.~\ref{fig:lypld_Lals_beta_0_sin0_sin0sq}, their $\mu$-dependence differs significantly from that of the exponential-kernel case, especially in the large-$\mu$ regime. For intermediate $\Lambda$ (e.g., $\Lambda=0.5$), $\lambda_L$ is a non-monotonic function of $\mu$: it first decreases at small $\mu$, reaches a minimum, and then increases toward a finite, $\mu$-independent value in the large-$\mu$ limit.  When this minimum drops below zero, which occurs in both models for sufficiently large $\Lambda$ (e.g., $\Lambda=2$ in (a) and $\Lambda=0.8$ in (b)), $\lambda_L$ vanishes in an intermediate-$\mu$ window and reappears ($\lambda_L > 0$) at larger $\mu$, signaling re-entrant quantum chaos. After re-entrance, $\lambda_L$ increases with $\mu$ until it reaches a saturation value $\lambda_L \approx 0.38$ in the large $\mu$ limit for both kernels.

Fig.~\ref{fig:lyp_min_beta_0_sin0_sin0sq} further compares the minimum positions $\mu^*$ and the corresponding minimum values $\lambda_L^*$ of the curves $\lambda_L(\mu)$ for the two memory kernels. As shown in Fig. \ref{fig:lyp_min_beta_0_sin0_sin0sq}(a), within the overlapping range of $\Lambda$ shown in the figure, $\lambda_L^*$ for $D(t) = \frac{\sin (\Lambda t)}{\pi t}$ is larger than that for $D(t) = \frac{\sin^2 (\Lambda t)}{\pi\Lambda t^2}$. This is consistent with the observation in Fig.~\ref{fig:lypld_Lals_beta_0_sin0_sin0sq} that the curve $\lambda_L(\mu)$ for the latter kernel reaches a lower minimum than that for the former. 
Therefore, this more pronounced downward dip of $\lambda_L(\mu)$ for $D(t) = \frac{\sin^2 (\Lambda t)}{\pi\Lambda t^2}$ compared to $D(t) = \frac{\sin (\Lambda t)}{\pi t}$ observed in Fig.~\ref{fig:lypld_Lals_beta_0_sin0_sin0sq}, indicates that a faster power-law decay of $D(t)$ and weaker memory effects suppress quantum chaos more efficiently.

Finally, in order to gain a more quantitative understanding of this large-$\mu$ behavior and clarify the role of the oscillations and the power-law decay in $D(t)$, we now examine the generalized Lorentz-type kernel defined as 
$D(t)=\frac{\Gamma(\frac{\nu}{2}+\frac{1}{2})\Lambda}{\sqrt{\pi}\Gamma(\frac{\nu}{2})} (1+\Lambda^2 t^2)^{-\frac{\nu}{2}-\frac{1}{2}}$.
The parameter $\nu$ facilitates the study of the crossover from $D(t) = \frac{\sin \Lambda t}{\pi t}\sim t^{-1}$ to $D(t) = \frac{\sin^2 \Lambda t}{\pi\Lambda t^2}\sim t^{-2}$.

\begin{figure}[t]
\centering
	\subfigure[]{\includegraphics[scale=.55]{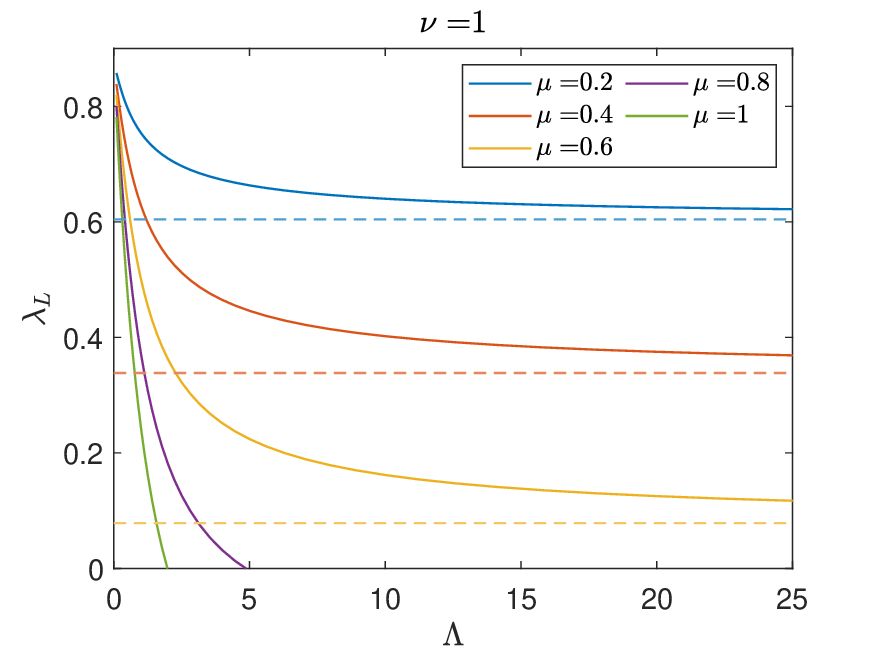}}
	\subfigure[]{\includegraphics[scale=.55]{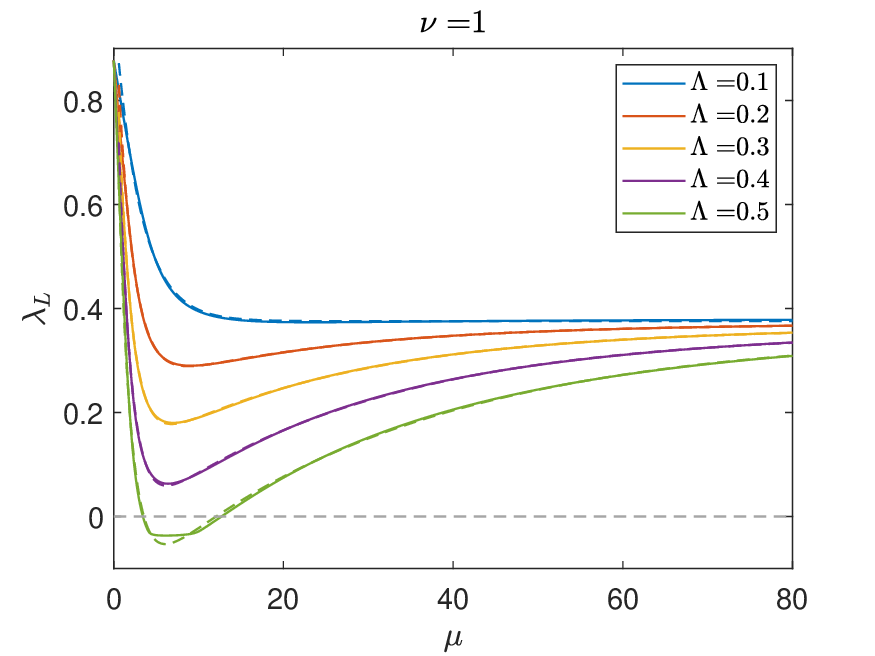}}
\caption{Lyapunov exponent $\lambda_L$ for the Lorentz-type memory kernel $D(t)=\frac{\Lambda}{\pi(1+\Lambda^2 t^2)}$. 
(a) $\lambda_L$ as a function of $\Lambda$ for various $\mu$ (solid lines), converging to the corresponding Markovian limit with $D(t)\propto\delta(t)$ (dashed horizontal lines) as $\Lambda\to\infty$. In this limit, $\lambda_L$ decreases monotonically with $\mu$ and eventually vanishes which is typical of a Markovian bath.
(b) $\lambda_L$ as a function of $\mu$ for various small $\Lambda$ (solid lines) where the dynamics is governed by the power-law decay of $D(t)$. Dashed lines corresponds to fits to a bi-exponential function Eq.~(\ref{eq:fitbi}). Results are qualitatively similar to that for $D(t)=\frac{\sin(\Lambda t)}{\pi t}$ and $D(t) = \frac{\sin^2 (\Lambda t)}{\pi\Lambda t^2}$.  In particular, we still observe non-monotonic and re-entrant behavior in $\mu$ for intermediate values of $\Lambda$ and $\lambda_L$ in the large-$\mu$ limit is approximately the same $\lambda_L \approx0.38$ for $\Lambda$ not too large. This indicates that oscillating behavior of the previous kernel has a limited impact on the dynamics.
}
\label{fig:lypLa_ldls_beta_0_Lorentz}
\end{figure}

In Fig.~\ref{fig:lypLa_ldls_beta_0_Lorentz}(a), we depict $\lambda_L(\Lambda)$ (solid lines) for the Lorentz-type $D(t)$ with $\nu=1$, which converges to the Markovian limit (dashed lines, $D(t)\propto\delta(t)$) as $\Lambda\to\infty$. Fitting $\lambda_L(\Lambda)$ to the form $\lambda_L(\Lambda)=a\Lambda^{-b}+c$ yields the saturation values $c(\mu)$ summarized in Table~\ref{tab:lambdaL_Markovian_comparison}. These values agree well with the corresponding Markovian limits. 
\begin{table}[t]
\centering
\caption{Comparison between the saturation values $c(\mu)$ obtained by
fitting $\lambda_L(\Lambda)=a\Lambda^{-b}+c$ and the corresponding
Markovian limits for several values of $\mu$.}
\label{tab:lambdaL_Markovian_comparison}
\begin{tabular*}{\columnwidth}{@{\extracolsep{\fill}}lcc@{}}
\toprule
$\mu$ & Fitted $c(\mu)$ & Markovian limit \\
\midrule
0.1 & 0.7376 & 0.7396 \\
0.2 & 0.6007 & 0.6043 \\
0.3 & 0.4661 & 0.4705 \\
0.4 & 0.3337 & 0.3384 \\
0.5 & 0.2033 & 0.2078 \\
0.6 & 0.0749 & 0.0786 \\
\bottomrule
\end{tabular*}
\end{table}

The dependence of $\lambda_L$ on the coupling $\mu$ for various small $\Lambda$ is depicted in  Fig.~\ref{fig:lypLa_ldls_beta_0_Lorentz}(b) (solid lines). In the weak-coupling $\mu < 1$ regime, $\lambda_L$ decreases rapidly with increasing $\mu$, and this decay grows with $\Lambda$. In the strong-coupling $\mu \gg 1$ regime, by contrast, $\lambda_L$ increases with $\mu$, and the curves for different $\Lambda$ begin to converge. $\lambda_L(\mu)$ is well described by a bi-exponential function (dashed lines)
\begin{align} \label{eq:fitbi}
  \lambda_L =a_1 e^{-b_1\mu} + a_2 e^{-b_2 \mu} + c , 
\end{align}
with fitting parameters $a_1, b_1, a_2, b_2, c$. The values of the fitted parameters $c(\Lambda)=0.3756$, $0.3710$, $0.3635$, $0.3555$, $0.3523$ for 
$\Lambda=0.1,~0.2, \dots, ~0.5$, 
respectively. This saturation value of $\lambda_L$ is close to the one obtained in the previous two power-law decay models $\approx 0.38 J$ at least in the region of  $\Lambda$ studied. Furthermore, the comparison with the two previously studied cases, $D(t) = \frac{\sin \Lambda t}{\pi t}\sim t^{-1}$ and $D(t) = \frac{\sin^2 \Lambda t}{\pi\Lambda t^2}\sim t^{-2}$, indicates that the large-$\mu$ convergence originates from the power-law tail of $D(t)$ so it is not related to the oscillations of these kernels $D(t)$.



\begin{figure*}[t]
\centering
\begin{minipage}{0.5\textwidth}
\centering \panel{(a)}{\includegraphics[scale=.55]{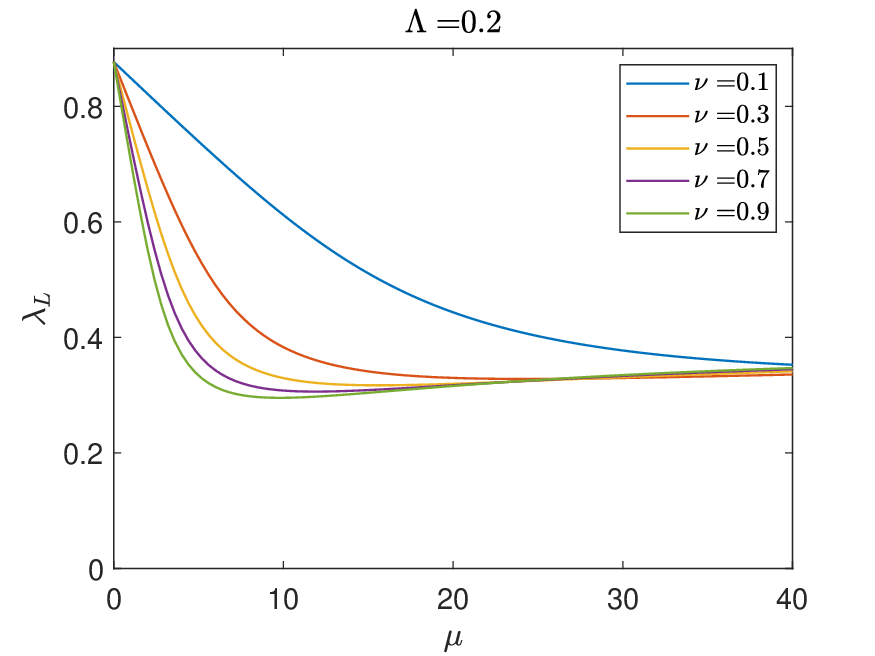}}
\end{minipage}\hfill
\begin{minipage}{0.5\textwidth}
\centering \panel{(b)}{\includegraphics[scale=.55]{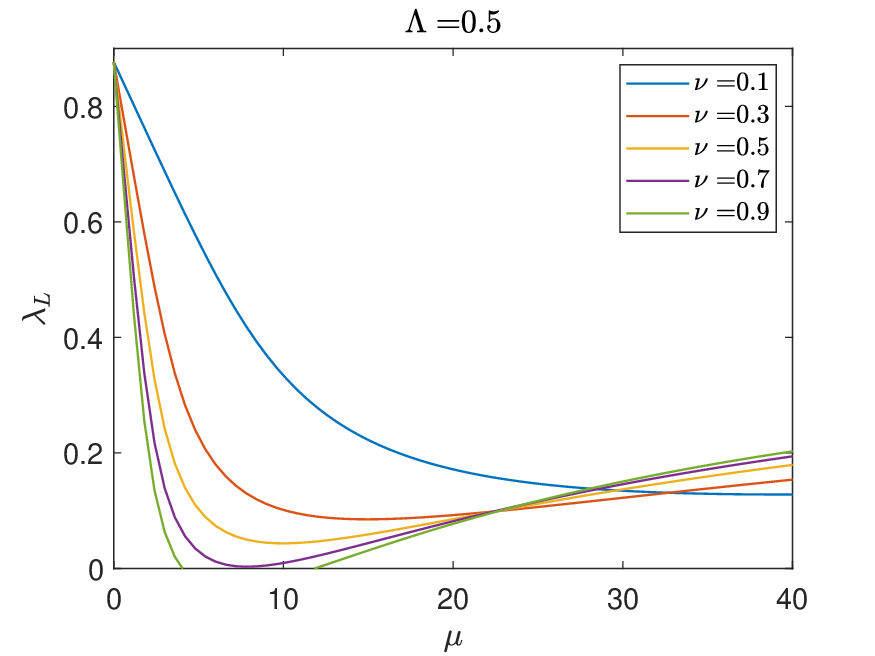}}
\end{minipage}\hfill
\begin{minipage}{0.5\textwidth}
  \centering \panel{(c)}{\includegraphics[scale=.55]{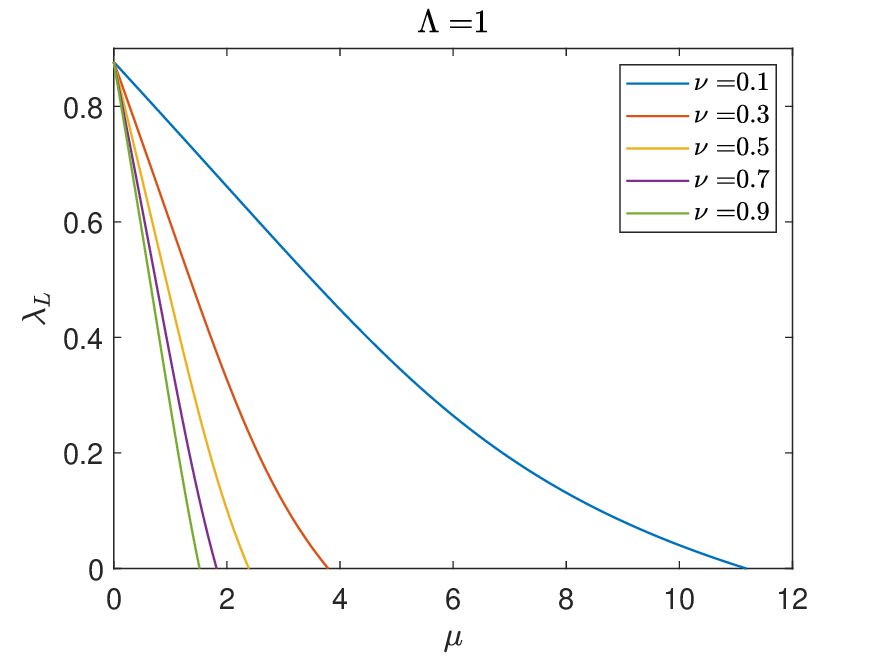}}
\end{minipage}\hfill
\begin{minipage}{0.5\textwidth}
  \centering \panel{(d)}{\includegraphics[scale=.55]{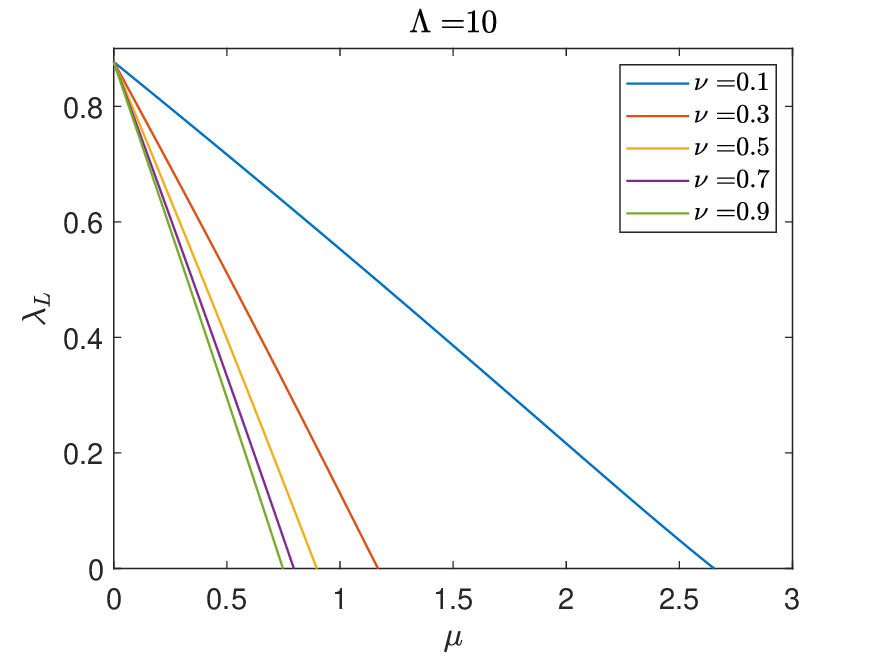}}
\end{minipage}
\caption{Lyapunov exponent $\lambda_L(\mu)$ for the Lorentz-type memory kernel $D(t)=\frac{\Gamma(\frac{\nu}{2}+\frac{1}{2})\Lambda}{\sqrt{\pi}\Gamma(\frac{\nu}{2})} (1+\Lambda^2 t^2)^{-\frac{\nu}{2}-\frac{1}{2}}$, shown for several values of the decay exponent $\nu$, with (a) $\Lambda=0.2$, (b) $\Lambda = 0.5$, (c) $\Lambda = 1$, and (d) $\Lambda = 10$. 
(a), (b) For small $\Lambda$, $\lambda_L(\mu)$ is non-monotonic in $\mu$, exhibiting a minimum followed by an upturn. Increasing $\nu$ weakens memory effects, producing stronger initial suppression of $\lambda_L$ and a lower minimum. At $\Lambda=0.5$, $\lambda_L$ for $\nu\gtrsim 0.7$ vanishes over a finite intermediate-$\mu$ interval before becoming nonzero again at larger $\mu$, signaling re-entrant chaos. (c), (d) In the weak-coupling region, the $\mu$ dependence becomes progressively more linear with increasing $\nu$ at $\Lambda=1$ and is nearly linear for all values of $\nu$ considered at $\Lambda=10$. This linearization, together with the broadening of the re-entrant region as $\Lambda$ increases, indicates a crossover toward approximately Markovian bath dynamics.}
\label{fig:lypld_nuls_La_p2_beta_0_Lorentz}
\end{figure*}

We now turn to the dependence of these results on the exponent $\nu$ in $D(t)=\frac{\Gamma(\frac{\nu}{2}+\frac{1}{2})\Lambda}{\sqrt{\pi}\Gamma(\frac{\nu}{2})} (1+\Lambda^2 t^2)^{-\frac{\nu}{2}-\frac{1}{2}}$, with $\nu>0$. Fig.~\ref{fig:lypld_nuls_La_p2_beta_0_Lorentz} shows results for $\lambda_L$ versus $\mu$ for several $\nu$ and $\Lambda$. Since $D(t)\propto t^{-1-\nu}$ at long times and the normalization of $D(t)$ fixes its integral, increasing $\nu$ at fixed $\Lambda$ suppresses the long-range temporal correlations of the bath and thus weakens memory effects, thereby generally reducing the Lyapunov exponent. For small $\Lambda$ (e.g., $\Lambda=0.2$ in (a) and $0.5$ in (b)), a larger $\nu$ clearly reduces $\lambda_L$ in the weak- and intermediate-$\mu$ regimes, thereby lowering the minimum of $\lambda_L(\mu)$. The opposite behavior observed for very large $\mu$ in this region is a consequence of the fact that, as $\nu$ increases, the minimum in $\lambda_L$ occurs for smaller values of $\mu$ so that the re-entrant behavior is observed earlier. Therefore, in this region, the Lyapunov exponent for larger $\nu$ is already increasing after re-entrance, while for small $\nu$ it is still approaching its minimum.

More specifically, at $\Lambda=0.5$, $\lambda_L(\mu)$ for $\nu=0.7$ and $0.9$ vanishes over a finite intermediate-$\mu$ interval before becoming positive again at larger $\mu$, signaling re-entrance into a region of quantum chaotic dynamics. Similar behavior is observed for the memory kernels $D(t) = \frac{\sin \Lambda t}{\pi t} \sim t^{-1}$ and $D(t) = \frac{\sin^2 \Lambda t}{\pi\Lambda t^2}\sim t^{-2}$ (as illustrated in Fig. \ref{fig:lypld_Lals_beta_0_sin0_sin0sq} and Fig. \ref{fig:lyp_min_beta_0_sin0_sin0sq}). These results suggest that, at small $\mu$, the bath acts perturbatively and suppresses chaotic dynamics, with the suppression becoming stronger as the bath correlation function $D(t)$ decays faster. At stronger coupling, however, this perturbative picture breaks down, and the power-law tail of $D(t)$, which scales as $\propto t^{-1-\nu}$, plays a non-negligible role in the upturn of $\lambda_L(\mu)$ after its minimum.

As $\Lambda$ increases, the weaker non-Markovian effects result in a wider re-entrant region. In Fig.~\ref{fig:lypld_nuls_La_p2_beta_0_Lorentz} (c) ($\Lambda = 1$) and (d) ($\Lambda = 10$), we focus on the weak-coupling region, without involving the excessively strong system-bath coupling regime. At $\Lambda = 1$, the decrease of $\lambda_L(\mu)$ becomes linear as $\nu$ increases, indicating a crossover of the bath from a non-Markovian type to an approximately Markovian one. At $\Lambda = 10$, the bath becomes almost Markovian, so $\lambda_L(\mu)$ are approximately linear for general $\nu$.

\section{Analytic results in the large \texorpdfstring{$\mu$}{mu} limit}
\label{sec:analytic_large_mu}

In this section, we analytically compute the Green's function and the Lyapunov exponent for the memory function $D(t)=\frac{\Lambda}{\pi(1 + \Lambda^2 t^2)}$  in the combined limit of large $\mu$ and small $\Lambda$ with the constraint that $\mu\Lambda \gg 1$. 

\subsection{Green's function}

The Green's function is directly determined by the spectral function $\rho(\omega)=-\frac{1}{\pi}\mathrm{Im}[G^R(\omega)]$, where
\begin{align}
G^R(\omega) = \frac{1}{\omega - \Sigma^R_s(\omega) -\mu D^R(\omega) +i\epsilon } , 
\end{align}
$\Sigma^R_s(t) = -\theta(t) J^2 (G^>(t)^3 - G^<(t)^3)$, and $D^R = -i \theta(t) D(t)$ due to the definition $D^>(t)=-\frac{i}{2}D(t)$ and the symmetry $D^>(t)=-D^<(-t)$.

\begin{figure}[t]
\centering
	\subfigure[]{\includegraphics[scale=.55]{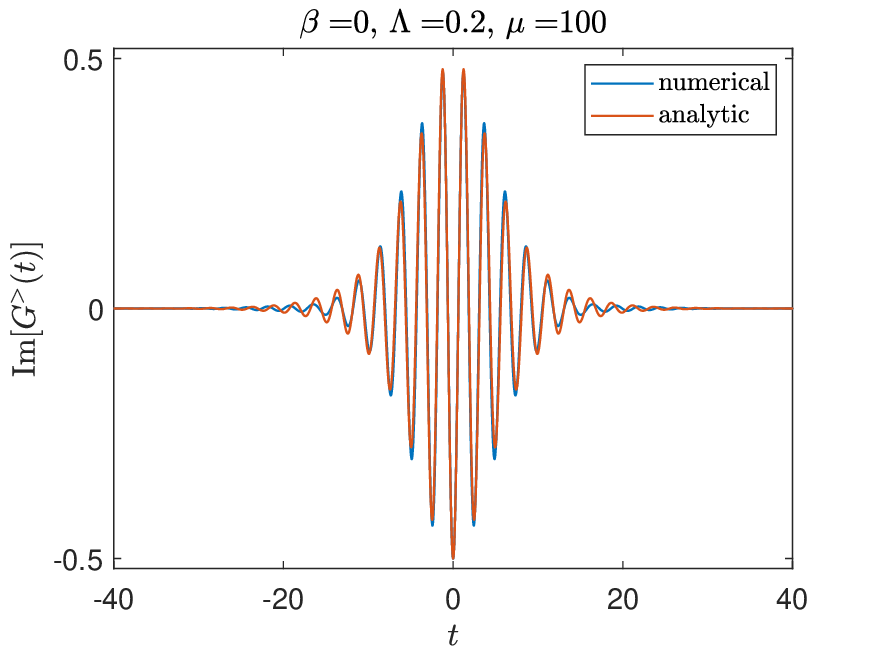}}
	\subfigure[]{\includegraphics[scale=.55]{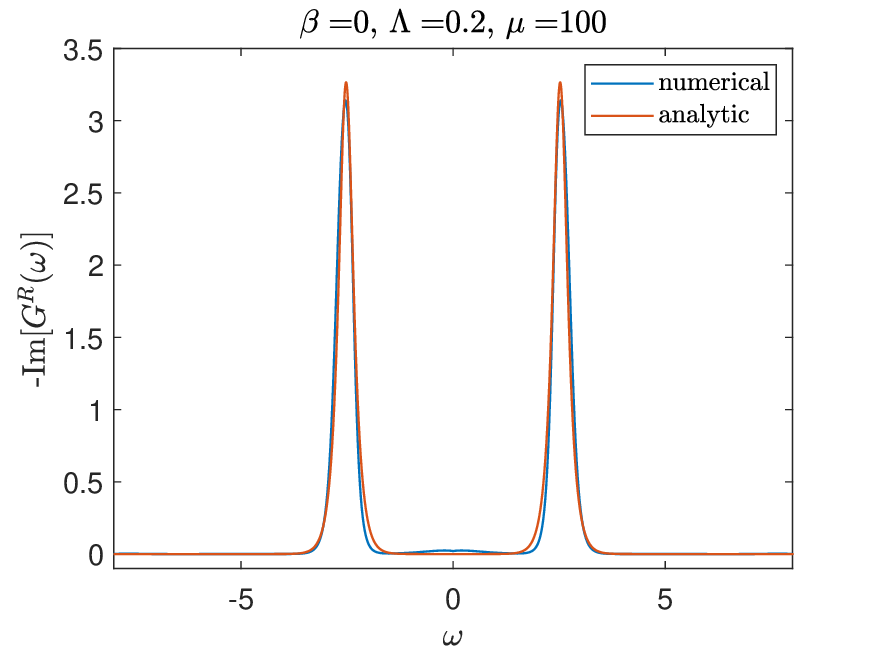}}
\caption{Comparison between the numerical solution (blue lines) and the analytic solution (orange lines) for the Lorentzian kernel at $\Lambda=0.2$, $\mu=100$ 
(a) $\mathrm{Im}[G^>(t)]$, compared with $-\frac{1}{2}\sech(a t)\cos(b t)$ in Eq.~\eqref{eq:gft_anly}, with $a=\sqrt{\frac{3}{2}}\frac{\pi J}{16}$ and $b=\sqrt{\frac{\mu\Lambda}{\pi}}$.
(b) $-\mathrm{Im}[G^R(\omega)]$, compared with $\frac{\pi}{4 a}(\sech\frac{\pi(\omega-b)}{2a} + \sech\frac{\pi(\omega+b)}{2a})$ in Eq.~\eqref{eq:gfw_anly}.}
\label{fig:gf_Lorentz_anly}
\end{figure}

We propose the ansatz for the Green's function 
\begin{align}
G^>(t)=-\frac{i}{2}\sech(a t)\cos(b t) .
\label{eq:gft_anly}
\end{align}
and find its validity by computing the parameters $a$ and $b$ from the spectral function through peak matching, and then comparing with the numerical results as in Fig. \ref{fig:gf_Lorentz_anly}.
By defining $g(\omega)=\omega - \Sigma^R_s(\omega) -\mu D^R(\omega) +i\epsilon$, the spectral function can be expressed as   
\begin{align}
\rho(\omega) = -\frac{1}{\pi}\mathrm{Im}[G^R(\omega)] = \frac{1}{\pi}\frac{\mathrm{Im}[g(\omega)]}{\mathrm{Re}[g(\omega)]^2 + \mathrm{Im}[g(\omega)]^2} .  
\end{align}
In the large-$\mu$ limit, with a fixed small $\Lambda$, the peak positions in $\rho(\omega)$ are determined by the condition $\mathrm{Re}[g(\omega)]=0$, while the peak amplitudes are determined by $\frac{1}{\mathrm{Im}[g(\omega)] }$.  

Specifically, the large-$\mu$ condition allows the approximation $\mathrm{Re}[g(\omega)] \approx \omega - \mu\mathrm{Re}[D^R(\omega)] $. Furthermore, at high frequencies with $\alpha=\omega/\Lambda\gg 1$, $D^R(\omega)$ admits the approximation   
\begin{align}
\mathrm{Re}[D^R(\omega)] 
=\frac{\Lambda}{\pi}\int_0^{\infty}\frac{\sin \alpha \Lambda t}{1 + \Lambda^2 t^2}dt 
= \frac{\Lambda}{\pi\omega} + O(\alpha^{-3}) .
\end{align}
Thus the condition $\mathrm{Re}[g(\omega)] = 0$ means $\omega - \frac{\mu\Lambda}{\pi\omega} = 0$, which gives the leading frequency $\omega_0=\sqrt{\frac{\mu\Lambda}{\pi}}$. This $\omega_0$, after inverse Fourier transform, corresponds to $b$ in  $G^>(t)=-\frac{i}{2}\sech(a t)\cos(b t)$, so we have $b=\omega_0=\sqrt{\frac{\mu\Lambda}{\pi}}$.

Furthermore, the matching of peak amplitude requires evaluating $-\mathrm{Im}[G^R(\omega)]$ and $\mathrm{Im}[g(\omega)]^{-1}$. The former is given by
\begin{align}
-\mathrm{Im}[G^R(\omega)] 
= \frac{\pi}{4 a}&\left(\sech\frac{\pi(\omega-b)}{2a} + \sech\frac{\pi(\omega+b)}{2a}\right) .
\label{eq:gfw_anly}
\end{align}
At $\omega=b=\sqrt{\frac{\mu\Lambda}{\pi}}$, its value is approximated as
\begin{align}
\left. -\mathrm{Im}[G^R(\omega)]\right|_{\omega=b} \approx& \frac{\pi}{4a} .
\end{align}
The latter involves two contributions. The first is
\begin{align}
\mathrm{Im}[D^R(\omega)]
= -\frac{1}{2}e^{-|\omega|/\Lambda} ,
\end{align}
whose magnitude at $\omega=b=\sqrt{\mu\Lambda/\pi}$ is
\begin{align}
\left|\mathrm{Im}[D^R(b)]\right|
=\frac{1}{2}e^{-b/\Lambda}
=\frac{1}{2}e^{-\sqrt{\mu/(\pi\Lambda)}} ,
\end{align}
and is therefore exponentially suppressed in the assumed small-$\Lambda$ regime with $\mu\Lambda\gg1$. The second contribution is
\begin{align}
\mathrm{Im}[\Sigma^R(\omega)]
= -\frac{J^2}{64}\big( &3F(\omega-b) + 3F(\omega+b)  \notag\\
&+F(\omega-3b) + F(\omega+3b)\big) ,
\end{align}
where
\begin{align}
F(\omega)
= \int_{-\infty}^{\infty}e^{i\omega t}\sech^3(at)\,dt
= \frac{\pi(a^2+\omega^2)}{2a^3}
\sech\!\left(\frac{\pi\omega}{2a}\right) .
\end{align}
Due to the exponential suppression $F(\omega)\sim e^{-\pi|\omega|/2a}$ in the large-$\omega$ regime, the values of $\mathrm{Im}[\Sigma^R(\omega)]$ at the peaks $\omega=\pm b$ are approximated as 
\begin{align}
\left.\mathrm{Im}[\Sigma^R(\omega)]\right|_{\omega=b} =& -\frac{3J^2}{64} 3F(0) = -\frac{J^2}{64} \frac{3\pi}{2a} .
\end{align}
Consequently, the matching of peak amplitude leads to 
\begin{align}
& -\mathrm{Im}[G^R(\omega)] = \frac{1}{-\mathrm{Im}[\Sigma^R(\omega)]}, \notag\\ 
\Rightarrow\qquad & \frac{\pi}{4a} = \frac{1}{\frac{J^2}{64} \frac{3\pi}{2a}}  
\quad\Rightarrow\quad  a=\sqrt{\frac{3}{2}}\frac{\pi J}{16}, 
\end{align}
which gives the value of $a$ in $G^>(t)=-\frac{i}{2}\sech(a t)\cos(b t)$. 
The parameter $a$ determines the exponential decay rate of the Green's function, and its value is independent of $\mu$, depending on the SYK coupling alone, even at strong coupling.

In summary, we solved for the Green's function
\begin{equation}
	G^R(t) = - i \theta(t) \sech(a t) \cos(b t) \, ,
\end{equation}
where
\begin{equation}
	a \equiv \sqrt{\frac{3}{2}} \frac{\pi J}{16} \, , 
	\quad
	b \equiv \sqrt{\frac{\mu \Lambda}{\pi}} \, .
\end{equation}
The Green's function therefore exhibits oscillations with angular frequency $b$ and an envelope that decays exponentially with rate $a$ at long times. In Fig. \ref{fig:gf_Lorentz_anly}, we compare the analytical and  numerical results for both $G^>(t)$ and $\rho(\omega)$ and find good agreement. A tentative physical interpretation of this factorization of the Green's function in a simple oscillations of frequency that only depends on the bath parameters and an exponential decay that only depends on the SYK coupling, hint that the dynamics is mostly controlled by the Hermitian SYK and the bath sole role is to bounce information back to the system, leading to the observed oscillations, without inducing any other dissipative effect. The following analytical calculation of the Lyapunov exponent will provide further support of this picture as it will be shown that it depends only on the SYK coupling $J$, as in the Hermitian SYK at infinity temperature, so the bath does not seems to induce any effect that may lead to the suppression of quantum chaos. 

\subsection{Lyapunov exponent in the large \texorpdfstring{$\mu$}{mu} limit}

The Lyapunov exponent $\lambda_L$ can be obtained by solving the kernel equation Eq. \ref{eq:ladder_fw}, which is $f(\omega) = 3J^2\tilde{G}^R(\omega)\tilde{G}^R(-\omega) [(G^>)^2 f](\omega)$, where $\tilde{G}^R(t) = - i \theta(t) \sech(a t) \cos(b t) e^{-\frac{\lambda_L}{2}t}$ and $G^>(t) = - \frac{i}{2} \sech(a t) \cos(b t)$. Since the Green's functions oscillate with frequency $b=\sqrt{\frac{\mu \Lambda}{\pi}}$, the eigenfunction $f(t)$ is expected to share the same oscillatory behavior. As a result, we propose the ansatz 
\begin{align}
f(t) = \sech^{p}(a t) \cos(b t) , 
\label{eq:ft_anly}
\end{align}
and determine $\lambda_L$ and the parameter $p$ by solving the kernel equation with the peak-matching method.

Define $h(t)=(G^>(t))^2 f(t) =-\frac{1}{4}\sech^{p+2}{(a t)}\cos^3(b t)$. The Fourier transform of $f(t)$, $\tilde{G}^R(t)$, and $h(t)$ are 
\begin{align}
f(\omega) = \frac{1}{2a}\left[S_{p}\left(\frac{\omega -b}{a}\right) + S_{p}\left(\frac{\omega +b}{a}\right)\right],
\label{eq:fw_anly}
\end{align}
\begin{align}
\tilde{G}^R(\omega) = -\frac{i}{4a}\left[X\left(\frac{\lambda_L}{8a} - i\frac{\omega -b}{4a}\right) + X\left(\frac{\lambda_L}{8a} - i\frac{\omega +b}{4a}\right)\right],
\end{align}
and
\begin{align}
h(\omega) =& -\frac{3}{32a}\left[S_{2+p}\left(\frac{\omega -b}{a}\right) + S_{2+p}\left(\frac{\omega +b}{a})\right) \right] \notag\\
& -\frac{1}{32a}\left[S_{2+p}\left(\frac{\omega -3b}{a}\right) + S_{2+p}\left(\frac{\omega +3b}{a}\right)\right] .
\end{align}
Here, the function $S_p(z)$ and $X(z)$ are defined as 
\begin{align}
S_p(z) =& \frac{2^{p-1}}{\Gamma(p)} \Gamma\left(\frac{p}{2} +i\frac{z}{2}\right) \Gamma\left(\frac{p}{2} -i\frac{z}{2}\right), \\
X(z) =& \psi\left(\frac{3}{4}+z\right) - \psi\left(\frac{1}{4}+z\right) , 
\end{align}
where $\psi(z)$ is the digamma function $\psi(z) = \Gamma'(z)/\Gamma(z)$. 

Inserting these formulas into the ladder equation, we obtain the equation for $\lambda_L(a)$ and $p(a)$ by matching the leading peak at $\omega=\pm b$:  
\begin{align}
S_{p}\left(\frac{\Omega}{a}\right) = \frac{9J^2}{256 a^2}\left|X\left(\frac{\lambda_L}{8a} - i\frac{\Omega}{4a}\right)\right|^2 S_{2+p}\left(\frac{\Omega}{a}\right), 
\label{eq:ladder_peak}
\end{align}
where $\Omega=\omega\pm b$. The distribution of peaks in $f(\omega)$ is symmetry about $\omega=0$, so we only need to focus on one of them, i.e., $\omega=b$. 

The evaluation of $\lambda_L$ and $p$ requires two $\omega$-independent equations. They can be obtained from the series expansion of Eq.~\ref{eq:ladder_peak} around $\omega=b$ to the second order, where the zeroth- and second-order terms survive.  The zeroth-order term gives 
\begin{align}
1 =  \frac{9 J^2}{256 a^2} X(\eta)^2 \frac{p}{p+1}, \qquad \eta=\frac{\lambda_L}{8a}, 
\label{eq:ladder_0th}
\end{align}
and the second-order one is
\begin{align}
&-\frac{1}{4} \psi_1\left(\frac{p}{2}\right)  \notag\\
=& \frac{9J^2}{256 a^2}\left|X\left(\eta \right)\right|^2  \frac{p}{p+1} \left[ - \frac{1}{4}\psi_1\left(\frac{p+2}{2}\right) - \frac{1}{16}M\left(\eta \right) \right], 
\end{align}
where
\begin{align}
M(z) =&  \frac{X(z)Z(z) - Y(z)^2}{X(z)^2 }, \qquad\notag\\ 
Y(z) =&  \psi_1\left(\frac{3}{4}+z\right) - \psi_1\left(\frac{1}{4}+z\right),\qquad\notag\\   
Z(z) =& \psi_2\left(\frac{3}{4}+z\right) - \psi_2\left(\frac{1}{4}+z\right),
\end{align}
and $\psi_1(z)=\psi'(z)$, $\psi_2(z)=\psi''(z)$, and the relation $S_{p+2}(0)/S_{p}(0)=p/(p+1)$ is applied.

\begin{figure}[t]
\centering
	\subfigure[]{\includegraphics[scale=.55]{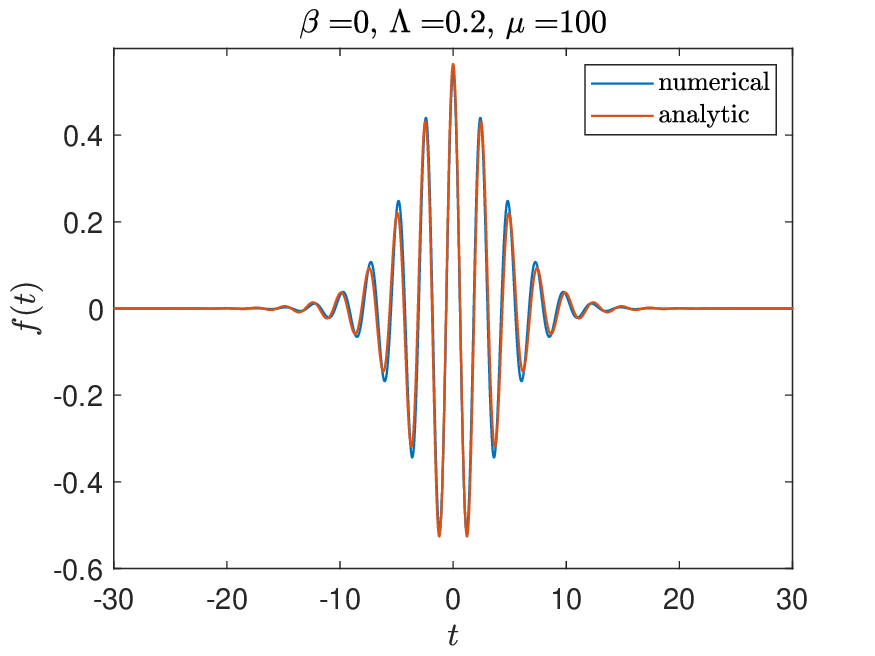}}
	\subfigure[]{\includegraphics[scale=.55]{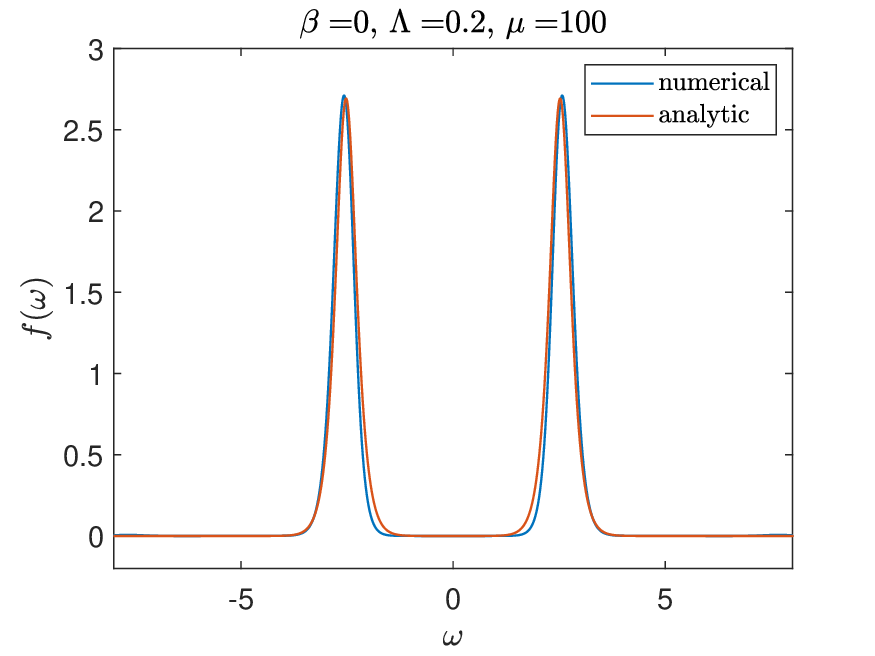}}
\caption{Comparison between the numerical (blue) and analytic (orange) solutions of the ladder equation for the Lorentzian kernel at $\beta=0$, $\Lambda=0.2$, and $\mu=100$. 
(a) $f(t)$; the analytic curve is $\mathrm{sech}^{p}(at)\cos(bt)$ in Eq~\eqref{eq:ft_anly}, with $p=1.6047$, $a=\sqrt{\frac{3}{2}}\frac{\pi J}{16}$, and $b=\sqrt{\mu\Lambda/\pi}$.
(b) $f(\omega)$; the analytic curve is $f(\omega) = \frac{1}{2a}(S_{p}(\frac{\omega -b}{a}) + S_{p}(\frac{\omega +b}{a}))$ in Eq.~\eqref{eq:fw_anly}, with $S_p(z) = 2^{p-1} |\Gamma(\frac{p}{2} +i\frac{z}{2})|^2/\Gamma(p)$.
}
\label{fig:f_Lorentz_anly}
\end{figure}

The second-order equation can be simplified by using the zeroth-order one and the identity $\psi_1(x)-\psi_1(x+1)=\frac{1}{x^2}$ as   
\begin{align}
p^2 =  \frac{16}{M(\eta)} , \qquad \eta=\frac{\lambda_L}{8a} .
\label{eq:ladder_2nd}
\end{align}
Inserting it back to Eq.~(\ref{eq:ladder_0th}) leads to a $p$-independent equation 
\begin{align}
S_{4/\sqrt{M(\eta)}}(0) =  \frac{9 J^2}{256 a^2} X(\eta)^2 S_{2+4/\sqrt{M(\eta)}}(0),
\end{align}
In this equation, $\eta=\frac{\lambda_L}{8a}$ appears only through the dimensionless combination, so $\lambda_L$ only depends on $a=\sqrt{\frac{3}{2}} \frac{\pi J}{16}$, which only depends on the SYK coupling.  The value of $\eta$ can be obtained numerically as $\eta^* \approx 0.1853$, which yields      
\begin{align}
p^* \approx 4/\sqrt{M(\eta^*)}\approx 1.6047,  \quad \lambda_L \approx 0.3565 J.
\end{align}
In Fig.~\ref{fig:f_Lorentz_anly}, we validate the obtained eigenfunction $f(t)$ and Lyapunov exponent $\lambda_L$ by comparing the analytic results with the numerical data.

In summary, in the limit $\mu \gg 1/\Lambda$ , $\lambda_L$ approaches a value independent of both $\mu$ and $\Lambda$, with its scale set by the SYK coupling $J$ only. Its numerical value, approximately $0.38 J$ as shown in Fig.~\ref{fig:lypLa_ldls_beta_0_Lorentz}(b), is close to the analytic prediction $\lambda_L\simeq 0.3565 J$. The validity of this analysis rests on the scale separation $b\gg a$, which is guaranteed by $\mu\Lambda\to \infty$ at fixed $J$. Under this condition, $G^R(t)$ and $f(t)$ oscillate rapidly, while the peaks of $\rho(\omega)$ and $f(\omega)$ near $\omega \simeq \pm b$ remain narrow and well separated, thereby justifying the peak-matching method. Physically, rapid system-bath information exchange on the timescale $b^{-1}$ coexists with long-lived bath memory on the timescale $\Lambda^{-1}$. Their combination suggests that information transferred to the bath may flow back into the system, helping to preserve chaotic dynamics even at strong system-bath coupling. The resulting non-zero $\lambda_L$ is determined by the intrinsic SYK coupling $J$, rather than by the system-bath coupling $\mu$ or the bath memory parameter $\Lambda$.


\section{Discussion and conclusions}\label{sec:conclusion}

In this paper, we have studied quantum chaos in the SYK model coupled to a non-Markovian bath, characterized by the Lyapunov exponent $\lambda_L$, the early-time exponential growth rate of the OTOC. Memory effects of the bath are described by the kernel $D(t)$ whose strength and range are controlled by the parameters $\Lambda$, $\nu$ and $\mu$. The kernel becomes a delta function, corresponding to a Markovian bath, in the $\Lambda \to \infty$ limit. We investigate $D(t)$ with different types of decays: exponential $D(t)=\frac{\Lambda}{2}e^{-\Lambda|t|}$, oscillating power-law $D(t)=\frac{\sin\Lambda t}{\pi t}\sim t^{-1}$ and $D(t)=\frac{\sin^2\Lambda t}{\pi\Lambda t^2}\sim t^{-2}$, and generalized Lorentz-type  $D(t)=\frac{\Gamma(\frac{\nu}{2}+\frac{1}{2})\Lambda}{\sqrt{\pi}\Gamma(\frac{\nu}{2})} (1+\Lambda^2 t^2)^{-\frac{\nu}{2}-\frac{1}{2}} \sim t^{-1-\nu}$.
We show that the bath suppresses quantum chaos but bath memory effects in general mitigate this suppression to the point that in a certain region of parameters, the Lyapunov exponent $\lambda_L$ remains positive for any strength of the system-bath coupling $\mu$.

For $D(t)$ decaying exponentially, $\lambda_L$ decreases monotonically with $\mu$ for any value of $\Lambda$. For sufficiently small $\Lambda < \Lambda_c \simeq 0.29$, $\lambda_L > 0$ for any $\mu$, namely, it saturates to a positive value in the large $\mu$ limit. For larger values of $\Lambda$, the evolution with $\mu$ resembles that of a Markovian bath \cite{Garcia2024}: $\lambda_L$ decreases monotonically until it vanishes at a critical value of $\mu (\Lambda)$. 

For $D(t)$ with a power-law decay, $\lambda_L$ is a non-monotonic function of $\mu$ at intermediate values of $\Lambda$. It first decreases for small $\mu$ but it then increases again to approach a saturation value in the large-$\mu$ limit. For certain parameter ranges, this minimum occurs at a negative value of $\lambda_L$ which means that quantum chaos is fully suppressed in an intermediate-$\mu$ window but, at sufficiently large $\mu$, it becomes positive again. For very large $\Lambda$, the results are similar to the Markovian limit, while for very small $\Lambda$, the decay towards a positive saturation value $\lambda_L > 0$ is monotonic in $\mu$.   
Intriguingly, the saturation value of $\lambda_L$, in the range of parameters we have studied, is similar for all power-law decaying $D(t)$ while it is different if the decay of the bath is exponential. 

Tuning the exponent $\nu$ that governs the power-law decay to larger values reduces bath correlations and therefore generally suppresses the Lyapunov exponent for fixed values of $\mu$ and $\Lambda$. 

These results are obtained from the solution of the saddle-point Schwinger-Dyson equations and the subsequent ladder integral equations  \cite{Maldacena2016} whose leading eigenvalue is directly related to the Lyapunov exponent. In the strong-coupling limit $\mu \gg 1$, with $\Lambda$ sufficiently small, we have obtained the explicit analytic result in Eq.~(\ref{eq:gft_anly}) for the Lorentz-type kernel. The Green's function in this case has simple oscillations, whose frequency depends only on the bath parameter, and an exponentially decaying envelope that only depends on the SYK coupling constant. These results suggest that the dynamics is governed by the Hermitian SYK, with the bath role being only to flow back information into the system rather than being irreversibly lost. The peak-matching analysis yields a Lyapunov exponent $\lambda_L \approx 0.3565J$, independent of $\mu$ and $\Lambda$, in good agreement with the numerical value $\lambda_L \approx 0.38J$ which further supports the picture that the dynamics is governed by the SYK model with the bath only bouncing information back into the system with no additional decoherence of dissipative effects. 


In summary, environmental memory effects, encoded by the long-time tail of the bath correlation function, protect quantum chaos against dissipation: contrary to a Markovian bath, a non-Markovian bath with a sufficiently long memory tail cannot fully suppress scrambling even at infinitely strong coupling. We believe that these results are not restricted to the SYK model but apply to broader classes of dissipative quantum many-body systems, so they provide an alternative avenue for engineering non-Markovian environments that preserve quantum coherence and chaotic dynamics. Generalizations of finite temperature and to other forms of system-bath coupling are interesting extensions of this work.

\begin{acknowledgments}
We were partially supported by the National Science Foundation of China
(NSFC), Individual Grant No.12374138.
\end{acknowledgments}

\bibliography{non_Markovian}

@article{Almeida2026,
  archiveprefix = {arXiv},
  author        = {G. Almeida and P. Ribeiro and M. Haque and L. S\'a},
  doi           = {10.48550/arXiv.2603.10815},
  eprint        = {2603.10815},
  issue         = { },
  journal       = {preprint},
  month         = {Mar},
  pages         = { },
  primaryclass  = {cond-mat.stat-mech},
  title         = {Dissipation- versus Chaos-Induced Relaxation in Non-Markovian Quantum Many-Body Systems},
  url           = {https://arxiv.org/abs/2603.10815},
  volume        = { },
  year          = {2026}
}

@article{Almheiri2024,
  archiveprefix = {arXiv},
  author        = {A. Almheiri and A. Milekhin and B. Swingle},
  doi           = {10.1007/JHEP08(2024)034},
  eprint        = {1912.04912},
  issue         = {8},
  journal       = {JHEP},
  month         = {Aug},
  pages         = {34},
  primaryclass  = {hep-th},
  title         = {Universal constraints on energy flow and SYK thermalization},
  url           = {https://link.springer.com/article/10.1007/JHEP08(2024)034},
  volume        = {2024},
  year          = {2024}
}

@article{Bagrets2017,
  archiveprefix = {arXiv},
  author        = {D. Bagrets and A. Altland  and A. Kamenev },
  doi           = {10.1016/j.nuclphysb.2017.06.012},
  eprint        = {1702.08902},
  issue         = {  },
  journal       = {Nucl. Phys. B },
  month         = {Aug},
  pages         = {727-752 },
  primaryclass  = {cond-mat.str-el},
  publisher     = {American Physical Society},
  title         = {Power-law out of time order correlation functions in the SYK model},
  url           = {https://www.sciencedirect.com/science/article/pii/S0550321317302079},
  volume        = {921},
  year          = {2017}
}

@article{Barchielli1991,
  archiveprefix = {arXiv},
  author        = {A. Barchielli and V. P. Belavkin},
  doi           = {10.1088/0305-4470/24/7/022},
  eprint        = {quant-ph/0512189},
  issue         = {7},
  journal       = {J. Phys. A: Math. Gen.},
  month         = {Apr},
  pages         = {1495},
  primaryclass  = {quant-ph},
  title         = {Measurements continuous in time and a posteriori states in quantum mechanics},
  url           = {https://iopscience.iop.org/article/10.1088/0305-4470/24/7/022},
  volume        = {24},
  year          = {1991}
}

@article{Bohigas1971b,
  author  = {O. Bohigas and J. Flores },
  doi     = {10.1016/0370-2693(71)90598-3},
  issue   = {4 },
  journal = {Phys. Lett. B },
  month   = {Mar },
  pages   = {261--263},
  title   = {Two-body random hamiltonian and level density},
  url     = {https://www.sciencedirect.com/science/article/pii/0370269371905983},
  volume  = {34},
  year    = {1971}
}

@article{Bohigas1984,
  author  = {O. Bohigas and M. J. Giannoni and C. Schmit },
  doi     = {10.1051/jphyslet:0198400450210101500},
  issue   = {21 },
  journal = {J. Physique Lett. },
  month   = {Nov },
  pages   = {1015 - 1022},
  title   = {Spectral properties of the Laplacian and random matrix theories},
  url     = {https://jphyslet.journaldephysique.org/en/articles/jphyslet/abs/1984/21/jphyslet_1984__45_21_1015_0/jphyslet_1984__45_21_1015_0.html},
  volume  = {45},
  year    = {1984}
}

@book{BreuerPetruccione2007,
  address   = {Oxford},
  author    = {Breuer, Heinz-Peter and Petruccione, Francesco},
  doi       = {10.1093/acprof:oso/9780199213900.001.0001},
  isbn      = {978-0-19-921390-0},
  publisher = {Oxford University Press},
  title     = {The Theory of Open Quantum Systems},
  year      = {2007}
}

@article{Chen2017,
  archiveprefix = {arXiv},
  author        = {Y. Chen and H. Zhai and P. Zhang},
  doi           = {10.1007/JHEP07(2017)150},
  eprint        = {1705.09818},
  issue         = {7},
  journal       = {JHEP},
  month         = {Jul},
  pages         = {150},
  primaryclass  = {hep-th},
  title         = {Tunable quantum chaos in the Sachdev-Ye-Kitaev model coupled to a thermal bath},
  url           = {https://link.springer.com/article/10.1007/JHEP07(2017)150},
  volume        = {2017},
  year          = {2017}
}

@article{Cotler2017,
  archiveprefix = {arXiv},
  author        = {J. S. Cotler and G. Gur-Ari and M. Hanada and J. Polchinski and P. Saad and S. H. Shenker and D. Stanford and A. Streicher and M. Tezuka},
  doi           = {10.1007/JHEP05(2017)118},
  eprint        = {1611.04650},
  issue         = {5 },
  journal       = {JHEP  },
  month         = {May },
  pages         = {118 },
  primaryclass  = {hep-th},
  title         = {Black Holes and Random Matrices},
  url           = {https://link.springer.com/article/10.1007/JHEP05(2017)118},
  volume        = {2017},
  year          = {2017}
}

@article{Deutsch1991,
  author    = {J. M. Deutsch},
  doi       = {10.1103/PhysRevA.43.2046},
  issue     = {4},
  journal   = {Phys. Rev. A},
  month     = {Feb},
  pages     = {2046--2049},
  publisher = {American Physical Society},
  title     = {Quantum statistical mechanics in a closed system},
  url       = {https://link.aps.org/doi/10.1103/PhysRevA.43.2046},
  volume    = {43},
  year      = {1991}
}

@article{french1971,
  author  = {J. B. French and S. S. M. Wong},
  doi     = {10.1016/0370-2693(71)90424-2},
  issn    = {0370-2693},
  journal = {Phys. Lett. B},
  number  = {1},
  pages   = {5 - 7},
  title   = {{Some random-matrix level and spacing distributions for fixed-particle-rank interactions}},
  url     = {http://www.sciencedirect.com/science/article/pii/0370269371904242},
  volume  = {35},
  year    = {1971}
}

@article{Garcia-Mata2023,
  author  = {I. Garc{\'\i}a-Mata and R. A. Jalabert and D. A. Wisniacki},
  doi     = {10.4249/scholarpedia.55237},
  issue   = {   },
  journal = {Scholarpedia},
  month   = {   },
  pages   = {55237},
  title   = {{O}ut-of-time-order correlations and quantum chaos},
  url     = {https://doi.org/10.4249/scholarpedia.55237},
  volume  = {18},
  year    = {2023}
}

@article{Garcia2016,
  archiveprefix = {arXiv},
  author        = {A. M. Garc\'{\i}a-Garc\'{\i}a and  J. J. M. Verbaarschot},
  doi           = {10.1103/PhysRevD.94.126010},
  eprint        = {1610.03816},
  issue         = {12},
  journal       = {Phys. Rev. D },
  month         = {Dec },
  numpages      = {13},
  pages         = {126010 },
  primaryclass  = {hep-th},
  publisher     = {American Physical Society},
  title         = {Spectral and thermodynamic properties of the Sachdev-Ye-Kitaev model},
  url           = {https://journals.aps.org/prd/abstract/10.1103/PhysRevD.94.126010},
  volume        = {94},
  year          = {2016}
}

@article{Garcia2017,
  archiveprefix = {arXiv},
  author        = {A. M. Garc\'{\i}a-Garc\'{\i}a and  J. J. M. Verbaarschot},
  doi           = {10.1103/PhysRevD.96.066012},
  eprint        = {1701.06593},
  issue         = {6 },
  journal       = {Phys. Rev. D },
  month         = {Sep },
  numpages      = {10},
  pages         = {066012 },
  primaryclass  = {hep-th},
  publisher     = {American Physical Society},
  title         = {Analytical spectral density of the Sachdev-Ye-Kitaev model at finite $N$},
  url           = {https://journals.aps.org/prd/abstract/10.1103/PhysRevD.96.066012},
  volume        = {96},
  year          = {2017}
}

@article{Garcia2018,
  author    = {Garc{\'{\i}}a-Garc{\'{\i}}a, Antonio M. and Loureiro, Bruno and Romero-Berm{\'u}dez, Aurelio and Tezuka, Masaki},
  doi       = {10.1103/PhysRevLett.120.241603},
  issue     = {24},
  journal   = {Phys. Rev. Lett.},
  month     = {Jun},
  numpages  = {6},
  pages     = {241603},
  publisher = {American Physical Society},
  title     = {Chaotic-Integrable Transition in the Sachdev-Ye-Kitaev Model},
  url       = {https://link.aps.org/doi/10.1103/PhysRevLett.120.241603},
  volume    = {120},
  year      = {2018}
}

@article{Garcia2023,
  archiveprefix = {arXiv},
  author        = {A. M.  Garc\'{\i}a-Garc\'{\i}a and L. S\'a and J. J. M. Verbaarschot and J. Zheng},
  doi           = {10.1103/PhysRevD.107.106006},
  eprint        = {2210.01695},
  issue         = {10},
  journal       = {Phys. Rev. D},
  month         = {May},
  numpages      = {27},
  pages         = {106006},
  primaryclass  = {hep-th},
  publisher     = {American Physical Society},
  title         = {Keldysh wormholes and anomalous relaxation in the dissipative Sachdev-Ye-Kitaev model},
  url           = {https://journals.aps.org/prd/abstract/10.1103/PhysRevD.107.106006},
  volume        = {107},
  year          = {2023}
}

@article{Garcia2024,
  archiveprefix = {arXiv},
  author        = {A. M. Garc\'{\i}a-Garc\'{\i}a and J. J. M. Verbaarschot and J. Zheng},
  doi           = {10.1103/PhysRevD.110.086010},
  eprint        = {2403.12359},
  issue         = {8},
  journal       = {Phys. Rev. D},
  month         = {Oct},
  numpages      = {18},
  pages         = {086010},
  primaryclass  = {hep-th},
  publisher     = {American Physical Society},
  title         = {Lyapunov exponent as a signature of dissipative many-body quantum chaos},
  url           = {https://journals.aps.org/prd/abstract/10.1103/PhysRevD.110.086010},
  volume        = {110},
  year          = {2024}
}

@article{Garcia2026,
  archiveprefix = {arXiv},
  author        = {A. M. Garc\'{\i}a-Garc\'{\i}a and Lucas S\'a and J. J. M. Verbaarschot and J. Zheng},
  doi           = {10.48550/arXiv.2605.27512},
  eprint        = {2605.27512},
  issue         = {},
  journal       = {preprint},
  month         = {May},
  pages         = {},
  primaryclass  = {hep-th},
  title         = {Many-Body Quantum Chaos At All Time Scales},
  url           = {https://arxiv.org/abs/2605.27512},
  volume        = {},
  year          = {2026}
}

@article{Gisin1992,
  archiveprefix = {},
  author        = {N. Gisin and I. C. Percival},
  doi           = {10.1088/0305-4470/25/21/023},
  eprint        = {},
  issue         = {21},
  journal       = {J. Phys. A: Math. Gen.},
  month         = {Nov},
  pages         = {5677},
  primaryclass  = {},
  title         = {The quantum-state diffusion model applied to open systems},
  url           = {https://iopscience.iop.org/article/10.1088/0305-4470/25/21/023},
  volume        = {25},
  year          = {1992}
}

@article{jackiw1985,
  author  = {Roman Jackiw},
  doi     = {10.1016/0550-3213(85)90448-1},
  issn    = {0550-3213},
  journal = {Nucl. Phys. B},
  pages   = {343 - 356},
  title   = {Lower dimensional gravity},
  url     = {http://www.sciencedirect.com/science/article/pii/0550321385904481},
  volume  = {252},
  year    = {1985}
}

@article{Jensen2016,
  archiveprefix = {arXiv},
  author        = {K. Jensen },
  doi           = {10.1103/PhysRevLett.117.111601},
  eprint        = {1605.06098 },
  issue         = {11 },
  journal       = {Phys. Rev. Lett. },
  month         = {Sep},
  numpages      = {6},
  pages         = { 111601  },
  primaryclass  = {hep-th },
  title         = {Chaos in ${\mathrm{AdS}}_{2}$ Holography },
  url           = {https://journals.aps.org/prl/abstract/10.1103/PhysRevLett.117.111601 },
  volume        = { 117 },
  year          = {2016}
}

@article{Kaufman2016,
  author    = {A. M. Kaufman and M. Eric Tai and A. Lukin and M. Rispoli and R. Schittko and P. M. Preiss  and M. Greiner},
  doi       = {10.1126/science.aaf6725},
  issue     = {6301},
  journal   = {Science},
  month     = {Aug},
  pages     = {794--800},
  publisher = {American Physical Society},
  title     = {Quantum thermalization through entanglement in an isolated many-body system},
  url       = {https://www.science.org/doi/abs/10.1126/science.aaf6725},
  volume    = {353},
  year      = {2016}
}

@article{Kawabata2023,
  archiveprefix = {arXiv},
  author        = {K. Kawabata and A. Kulkarni and J. Li and T. Numasawa and S. Ryu},
  doi           = {10.1103/PhysRevB.108.075110},
  eprint        = {2210.04093},
  issue         = {7},
  journal       = {Phys. Rev. B},
  month         = {Aug},
  numpages      = {14},
  pages         = {075110},
  primaryclass  = {cond-mat.stat-mech},
  publisher     = {American Physical Society},
  title         = {Dynamical quantum phase transitions in Sachdev-Ye-Kitaev Lindbladians},
  url           = {https://journals.aps.org/prb/abstract/10.1103/PhysRevB.108.075110},
  volume        = {108},
  year          = {2023}
}

@misc{Kitaev2015,
  author  = {A. Kitaev},
  date    = {2015},
  note    = {Part 1: \url{https://online.kitp.ucsb.edu/online/entangled15/kitaev/}; Part 2: \url{https://online.kitp.ucsb.edu/online/entangled15/kitaev2/}},
  title   = {Talks in KITP},
  url     = {https://online.kitp.ucsb.edu/online/entangled15/kitaev/},
  urldate = {},
  year    = {2015}
}

@article{Kulkarni2022,
  archiveprefix = {arXiv},
  author        = {A. Kulkarni and T. Numasawa and S. Ryu},
  doi           = {10.1103/PhysRevB.106.075138},
  eprint        = {2112.13489},
  issue         = {7},
  journal       = {Phys. Rev. B},
  month         = {Aug},
  numpages      = {9},
  pages         = {075138},
  primaryclass  = {cond-mat.stat-mech},
  publisher     = {American Physical Society},
  title         = {Lindbladian dynamics of the Sachdev-Ye-Kitaev model},
  url           = {https://journals.aps.org/prb/abstract/10.1103/PhysRevB.106.075138},
  volume        = {106},
  year          = {2022}
}

@article{Larkin1969,
  archiveprefix = {},
  author        = {A. I. Larkin and Yu. N. Ovchinnikov},
  doi           = {},
  eprint        = {},
  issue         = {6},
  journal       = {JETP},
  month         = {Nov},
  pages         = {1200--1205},
  primaryclass  = {},
  title         = {Quasiclassical Method in the Theory of Superconductivity},
  url           = {https://jetp.ras.ru/cgi-bin/e/index/e/28/6/p1200?a=list},
  volume        = {28},
  year          = {1969}
}

@article{Liu2024,
  archiveprefix = {arXiv},
  author        = {J. Liu and R. Meyer and Z. Xian},
  doi           = {10.1007/JHEP08(2024)092},
  eprint        = {2403.07115},
  issue         = {8},
  journal       = {JHEP},
  month         = {Aug},
  pages         = {92},
  primaryclass  = {hep-th},
  title         = {Operator size growth in Lindbladian SYK},
  url           = {https://link.springer.com/article/10.1007/JHEP08(2024)092},
  volume        = {2024},
  year          = {2024}
}

@article{Liu2026,
  archiveprefix = {arXiv},
  author        = {X. Liu and J. Zheng and A. M. Garc\'{\i}a-Garc\'{\i}a},
  doi           = {10.48550/arXiv.2602.02750},
  eprint        = {2602.02750},
  issue         = { },
  journal       = {preprint},
  month         = {Mar},
  pages         = { },
  primaryclass  = {quant-ph},
  title         = {Inducing, and enhancing, many-body quantum chaos by continuous monitoring},
  url           = {https://arxiv.org/abs/2602.02750},
  volume        = { },
  year          = {2026}
}

@article{Maldacena2016,
  archiveprefix = {arXiv},
  author        = {J. Maldacena and D. Stanford },
  doi           = {10.1103/PhysRevD.94.106002},
  eprint        = {1604.07818 },
  issue         = {10 },
  journal       = {Phys. Rev. D  },
  month         = {Nov},
  pages         = { 106002  },
  primaryclass  = {hep-th },
  title         = {Remarks on the Sachdev-Ye-Kitaev model },
  url           = {https://journals.aps.org/prd/abstract/10.1103/PhysRevD.94.106002 },
  volume        = { 94 },
  year          = {2016}
}

@article{Maldacena2016b,
  archiveprefix = {arXiv},
  author        = {J. Maldacena and S. H. Shenker and D. Stanford},
  doi           = {10.1007/JHEP08(2016)106},
  eprint        = {1503.01409},
  issue         = {8},
  journal       = {JHEP},
  pages         = {106},
  primaryclass  = {hep-th},
  title         = {A bound on chaos},
  url           = {https://link.springer.com/article/10.1007/JHEP08(2016)106},
  volume        = {08},
  year          = {2016}
}

@article{Mertens2023,
  archiveprefix = {arXiv},
  author        = {T. G. Mertens and G. J. Turiaci },
  doi           = {10.1007/s41114-023-00046-1},
  eprint        = {2210.10846},
  issue         = {1 },
  journal       = {Living rev. relativ.  },
  month         = {Jul },
  pages         = {4 },
  primaryclass  = {hep-th},
  title         = {Solvable models of quantum black holes: a review on Jackiw-Teitelboim gravity},
  url           = {https://link.springer.com/article/10.1007/s41114-023-00046-1},
  volume        = {26},
  year          = {2023}
}

@article{Nosaka2021,
  archiveprefix = {arXiv},
  author        = {T. Nosaka and T. Numasawa },
  doi           = {10.1007/JHEP02(2021)150},
  eprint        = {2009.10759},
  issue         = {2},
  journal       = {JHEP},
  month         = {Feb},
  pages         = {150},
  primaryclass  = {hep-th},
  title         = {Chaos exponents of SYK traversable wormholes},
  url           = {https://link.springer.com/article/10.1007/JHEP02(2021)150},
  volume        = {2021},
  year          = {2021}
}

@article{Polchinski2015,
  archiveprefix = {arXiv},
  author        = {J. Polchinski},
  doi           = {10.48550/arXiv.1505.08108},
  eprint        = {1505.08108},
  issue         = {},
  journal       = {preprint},
  month         = {May},
  pages         = {},
  primaryclass  = {hep-th},
  title         = {Chaos in the black hole S-matrix},
  url           = {https://arxiv.org/abs/1505.08108},
  volume        = {},
  year          = {2015}
}

@article{Rigol2008,
  author  = {M. Rigol and V. Dunjko and M. Olshanii},
  doi     = {10.1038/nature06838},
  issue   = {7189},
  journal = {Nature},
  month   = {Aug},
  pages   = {854--858},
  title   = {Thermalization and its mechanism for generic isolated quantum systems},
  url     = {https://www.nature.com/articles/nature06838},
  volume  = {452},
  year    = {2008}
}

@article{Sa2022,
  archiveprefix = {arXiv},
  author        = {L. S\'a and P. Ribeiro and T. Prosen},
  doi           = {10.1103/PhysRevResearch.4.L022068},
  eprint        = {2112.12109},
  issue         = {2},
  journal       = {Phys. Rev. Res.},
  month         = {Jun},
  numpages      = {8},
  pages         = {L022068},
  primaryclass  = {cond-mat.stat-mech},
  publisher     = {American Physical Society},
  title         = {Lindbladian dissipation of strongly-correlated quantum matter},
  url           = {https://journals.aps.org/prresearch/abstract/10.1103/PhysRevResearch.4.L022068},
  volume        = {4},
  year          = {2022}
}

@article{Sachdev1993,
  archiveprefix = {arXiv},
  author        = {S. Sachdev and J. Ye },
  doi           = {10.1103/PhysRevLett.70.3339},
  eprint        = {cond-mat/9212030},
  issue         = {21 },
  journal       = {Phys. Rev. Lett. },
  month         = {May},
  pages         = {3339--3342 },
  primaryclass  = {cond-mat},
  title         = {Gapless spin-fluid ground state in a random quantum Heisenberg magnet},
  url           = {https://journals.aps.org/prl/abstract/10.1103/PhysRevLett.70.3339},
  volume        = {70},
  year          = {1993}
}

@article{Sachdev2015,
  archiveprefix = {arXiv},
  author        = {S. Sachdev},
  doi           = {10.1103/PhysRevX.5.041025},
  eprint        = {1506.05111},
  issue         = {4 },
  journal       = {Phys. Rev. X },
  month         = {Nov},
  pages         = {041025  },
  primaryclass  = {hep-th},
  title         = {Bekenstein-Hawking Entropy and Strange Metals},
  url           = {https://journals.aps.org/prx/abstract/10.1103/PhysRevX.5.041025},
  volume        = {5},
  year          = {2015}
}

@article{Sekino2008,
  author  = {Y. Sekino and L. Susskind},
  doi     = {10.1088/1126-6708/2008/10/065},
  issue   = {10},
  journal = {JHEP},
  month   = {Oct},
  pages   = {065},
  title   = {Fast scramblers},
  url     = {https://iopscience.iop.org/article/10.1088/1126-6708/2008/10/065},
  volume  = {2008},
  year    = {2008}
}

@article{Srednicki1994,
  author    = {M. Srednicki},
  doi       = {10.1103/PhysRevE.50.888},
  issue     = {2},
  journal   = {Phys. Rev. E},
  month     = {Aug},
  pages     = {888--901},
  publisher = {American Physical Society},
  title     = {Chaos and quantum thermalization},
  url       = {https://link.aps.org/doi/10.1103/PhysRevE.50.888},
  volume    = {50},
  year      = {1994}
}

@article{Srednicki1999,
  author    = {M. Srednicki},
  doi       = {10.1088/0305-4470/32/7/007},
  issue     = {7},
  journal   = {J. Phys. A: Math. Gen. },
  month     = {Feb},
  pages     = {1163},
  publisher = {American Physical Society},
  title     = {The approach to thermal equilibrium in quantized chaotic systems},
  url       = {https://doi.org/10.1088/0305-4470/32/7/007},
  volume    = {32},
  year      = {1999}
}

@article{Srivatsa2024,
  archiveprefix = {arXiv},
  author        = {N. S. Srivatsa and C. von Keyserlingk},
  doi           = {10.1103/PhysRevB.109.125149},
  eprint        = {2212.06180},
  issue         = {12},
  journal       = {Phys. Rev. B},
  month         = {Mar},
  numpages      = {10},
  pages         = {125149},
  primaryclass  = {quant-ph},
  publisher     = {American Physical Society},
  title         = {Operator growth hypothesis in open quantum systems},
  url           = {https://journals.aps.org/prb/abstract/10.1103/PhysRevB.109.125149},
  volume        = {109},
  year          = {2024}
}

@article{Swingle2018,
  author  = {B. Swingle},
  doi     = {10.1038/s41567-018-0295-5},
  issue   = {10},
  journal = {Nature Phys.},
  month   = {Oct},
  pages   = {988--990},
  title   = {Unscrambling the physics of out-of-time-order correlators},
  url     = {https://www.nature.com/articles/s41567-018-0295-5},
  volume  = {14},
  year    = {2018}
}

@article{Tasaki1998,
  author    = {H. Tasaki},
  doi       = {10.1103/PhysRevLett.80.1373},
  issue     = {7},
  journal   = {Phys. Rev. Lett.},
  month     = {Feb},
  pages     = {1373--1376},
  publisher = {American Physical Society},
  title     = {From Quantum Dynamics to the Canonical Distribution: General Picture and a Rigorous Example},
  url       = {https://link.aps.org/doi/10.1103/PhysRevLett.80.1373},
  volume    = {80},
  year      = {1998}
}

@article{teitelboim1983,
  author  = {Claudio Teitelboim},
  doi     = {10.1016/0370-2693(83)90012-6},
  issn    = {0370-2693},
  journal = {Phys. Lett. B},
  number  = {1},
  pages   = {41 - 45},
  title   = {{Gravitation and {H}amiltonian structure in two spacetime dimensions}},
  url     = {http://www.sciencedirect.com/science/article/pii/0370269383900126},
  volume  = {126},
  year    = {1983}
}

@article{Wiseman1993,
  archiveprefix = {},
  author        = {H. M. Wiseman and G. J. Milburn},
  doi           = {10.1103/PhysRevA.47.1652},
  eprint        = {},
  issue         = {3},
  journal       = {Phys. Rev. A},
  month         = {Mar},
  pages         = {1652--1666},
  primaryclass  = {},
  publisher     = {American Physical Society},
  title         = {Interpretation of quantum jump and diffusion processes illustrated on the Bloch sphere},
  url           = {https://journals.aps.org/pra/abstract/10.1103/PhysRevA.47.1652},
  volume        = {47},
  year          = {1993}
}

@book{Wiseman2009,
  author    = {H. M. Wiseman and G. J. Milburn},
  doi       = {10.1017/CBO9780511813948},
  place     = {Cambridge},
  publisher = {Cambridge University Press},
  title     = {Quantum Measurement and Control},
  url       = {https://www.cambridge.org/core/books/quantum-measurement-and-control/F78F445CD9AF00B10593405E9BAC6B9F},
  year      = {2009}
}

@article{Zhang2019,
  archiveprefix = {arXiv},
  author        = {P. Zhang},
  doi           = {10.1103/PhysRevB.100.245104},
  eprint        = {1909.10637},
  issue         = {24},
  journal       = {Phys. Rev. B},
  month         = {Dec},
  numpages      = {8},
  pages         = {245104},
  primaryclass  = {cond-mat.str-el},
  publisher     = {American Physical Society},
  title         = {Evaporation dynamics of the Sachdev-Ye-Kitaev model},
  url           = {https://journals.aps.org/prb/abstract/10.1103/PhysRevB.100.245104},
  volume        = {100},
  year          = {2019}
}

@article{Zheng2026,
  archiveprefix = {arXiv},
  author        = { J. Zheng and J. Dukelsky and R. A. Molina and A. M. Garc\'{\i}a-Garc\'{\i}a},
  doi           = {10.1103/m3ww-1fnj},
  eprint        = {2510.15793},
  issue         = {6},
  journal       = {Phys. Rev. D},
  month         = {Mar},
  numpages      = {8},
  pages         = {066018},
  primaryclass  = {quant-ph},
  publisher     = {American Physical Society},
  title         = {Role of exceptional points in the dynamics of the Lindblad Sachdev-Ye-Kitaev model},
  url           = {https://journals.aps.org/prd/abstract/10.1103/m3ww-1fnj},
  volume        = {113},
  year          = {2026}
}

\appendix

\section{Derivation of kernel function for OTOC}\label{app:kernel}

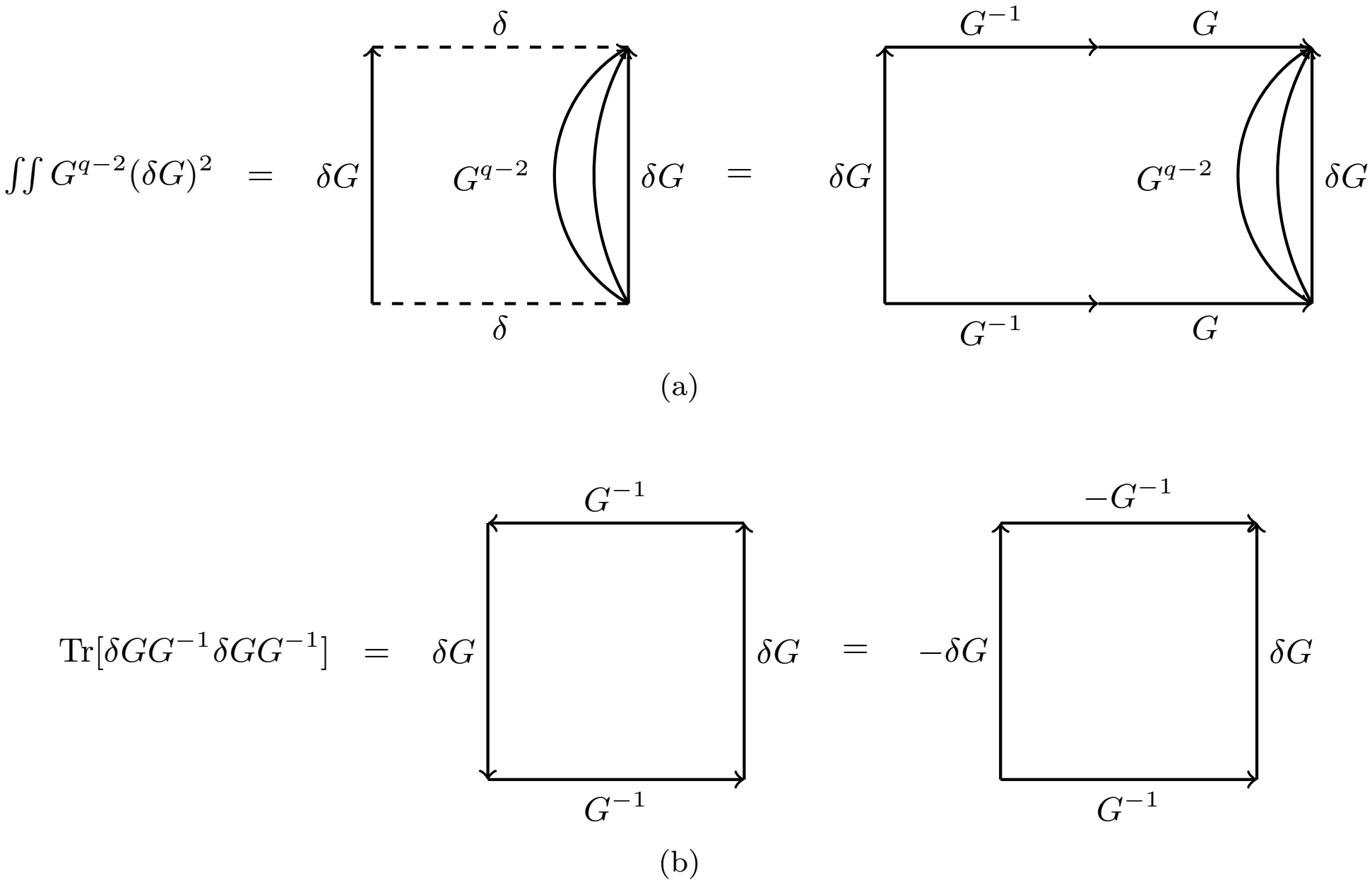
\begin{figure*}[!tb]
\centering
\subfigure[]{
\begin{tikzpicture}[scale=.4]
\node[anchor=east] at (-2,3) {$\iint G^{q-2}(\delta G)^2 ~~=$};
\draw[thick,->] (0,0) -- (0,6) node()[left]{}; 
\draw[thick,dashed] (0,6) -- (6,6) node()[left]{};
\draw[thick,->] (6,0) -- (6,6) node()[left]{};
\draw[thick,dashed] (6,0) -- (0,0) node()[left]{};
\node[anchor=north] at (3,0) {$\delta$};
\node[anchor=west] at (6,3) {$\delta G$};
\node[anchor=south] at (3,6) {$\delta$};
\node[anchor=east] at (0,3) {$\delta G$};
\draw[thick,->] (6,0) arc(210:150:6) node()[left]{};
\draw[thick,->] (6,0) arc(240:120:3.4641) node()[left]{};
\node[anchor=east] at (4,3) {$G^{q-2}$};
\node[anchor=west] at (8,3) {$=$};
\draw[thick,->] (12,0) -- (12,6) node()[left]{}; 
\draw[thick,->] (12,6) -- (17,6) node()[left]{};
\draw[thick,->] (17,6) -- (22,6) node()[left]{};
\draw[thick,->] (22,0) -- (22,6) node()[left]{};
\draw[thick,->] (12,0) -- (17,0) node()[left]{};
\draw[thick,->] (17,0) -- (22,0) node()[left]{};
\node[anchor=north] at (14.5,0) {$G^{-1}$};
\node[anchor=north] at (19.5,0) {$G$};
\node[anchor=west] at (22,3) {$\delta G$};
\node[anchor=south] at (14.5,6) {$G^{-1}$};
\node[anchor=south] at (19.5,6) {$G$};
\node[anchor=east] at (12,3) {$\delta G$};
\draw[thick,->] (22,0) arc(210:150:6) node()[left]{};
\draw[thick,->] (22,0) arc(240:120:3.4641) node()[left]{};
\node[anchor=east] at (20,3) {$G^{q-2}$};
\end{tikzpicture}
}
\par\medskip
\subfigure[]{
\begin{tikzpicture}[scale=.4]
\node[anchor=east] at (-2,3) {$\mathrm{Tr}[\delta G G^{-1} \delta G G^{-1}] ~~=$};
\draw[thick,->] (0,0) -- (6,0) node()[left]{}; 
\draw[thick,->] (6,0) -- (6,6) node()[left]{}; 
\draw[thick,->] (6,6) -- (0,6) node()[left]{}; 
\draw[thick,->] (0,6) -- (0,0) node()[left]{}; 
\node[anchor=north] at (3,0) {$G^{-1}$};
\node[anchor=west] at (6,3) {$\delta G$};
\node[anchor=south] at (3,6) {$G^{-1}$};
\node[anchor=east] at (0,3) {$\delta G$};
\node[anchor=west] at (8,3) {$=$};
\draw[thick,->] (12,0) -- (18,0) node()[left]{}; 
\draw[thick,->] (18,0) -- (18,6) node()[left]{}; 
\draw[thick,->] (12,6) -- (18,6) node()[left]{}; 
\draw[thick,->] (12,0) -- (12,6) node()[left]{}; 
\node[anchor=north] at (15,0) {$G^{-1}$};
\node[anchor=west] at (18,3) {$\delta G$};
\node[anchor=south] at (15,6) {$-G^{-1}$};
\node[anchor=east] at (12,3) {$-\delta G$};
\end{tikzpicture}
}
\caption{Diagrammatical expression of two terms in $iS^{(2)}$.  }
\label{fig:iS2_diagram}
\end{figure*}

In this appendix, we give a brief derivation of the kernel used in computation of OTOC based on the work \cite{Nosaka2021}. The main idea is by expressing the OTOC $F(t_1,t_2;t_3,t_4)$ in Keldysh formalism and evaluating its second-order perturbation: 
\begin{align}
&F(t_1,t_2;t_3,t_4) \notag \\*
&\quad = \frac{1}{N(N-1)}\sum_{i\neq j}\int D\chi ~ 
\chi_i(t_1)\chi_j(t_3)\chi_i(t_2)\chi_j(t_4)e^{iS[\chi]} \notag \\*
&\quad = \int DG D\Sigma ~ G(z_1,z_2)G(z_3,z_4)e^{iS_{eff}[G,\Sigma]} \notag \\*
&\quad = \int DG D\Sigma ~ (G_c+\delta G)(G_c+\delta G) 
e^{iS_{eff}^{(0)}+iS_{eff}^{(1)}+iS_{eff}^{(2)}} ,
\end{align}
where $G_c$ represents the (on-shell) Green's function, and the $1/N$ correlation of OTOC is attributed to the perturbations $\delta G,~\delta\Sigma \sim O(1/\sqrt{N})$.  The leading-order $i S_{eff}^{(0)}$ depends on $G_c$ and $\Sigma_c$ only, providing information in the large-$N$ (classical) limit. The first-order $i S_{eff}^{(1)}=0$ at the saddle point, after imposing equations of motion (SD equations).  The second-order $i S_{eff}^{(2)}$ is the first non-trivial term capturing quantum chaotic behavior, which is a quadratic form in $(\delta G)^2$,  $(\delta \Sigma)^2$,  $\delta G \delta \Sigma$.

The construction of effective action $iS_{eff}[G,\Sigma]$ needs to use the Keldysh contour illustrated in Fig. \ref{fig:Keldysh_contour} (b), which contains two forward and two backward branches. The expression of effective action, derived with a method similar to that used for Eq. \ref{eq:action_eff}, gives 
\begin{align}
i S_{eff} &= \frac{N}{2}\ln\det\left(
r^a\delta_{ab}\delta_{\alpha\beta}\partial + t_{ab}i\Sigma_{\alpha\beta}^{ab}
\right) \notag \\*
&\quad - \frac{N}{2}\frac{J^2}{q}\iint t_{ab}(iG^{ab}_{\alpha\beta}(t,t'))^q \notag \\*
&\quad - \frac{N}{2}\iint t_{ab}\Sigma^{ab}_{\alpha\beta}G^{ab}_{\alpha\beta} \notag \\*
&\quad + N\frac{\mu}{2}\iint t_{ab}D^{ab}_{\alpha\beta}(t,t')G^{ab}_{\alpha\beta}(t,t') ,
\label{eq:action_otoc_eff}
\end{align}
where $a,b\in\{\pm\}$ denote forward/backward sections and $\alpha,\beta\in\{1,2\}$ label two folds of the Keldysh contour. Besides, $r^{a}=\pm 1$ when $a=\pm$, and $t_{++} = t_{--} =1$ and $t_{+-}=t_{-+}=-1$.

In order to compute $i S_{eff}$, we first define  
\begin{align}
A_{\alpha\beta}^{ab} &= r^a\delta_{ab}\delta_{\alpha\beta}\partial + t_{ab}i\Sigma_{\alpha\beta}^{ab}, \notag \\*
B_{\alpha\beta}^{ab} &= iG_{\alpha\beta}^{ab}, \notag \\*
C_{\alpha\beta}^{ab} &= it^{ab}\Sigma_{\alpha\beta}^{ab} .
\end{align}
$A_{\alpha\beta}^{ab}$, $B_{\alpha\beta}^{ab}$, $C_{\alpha\beta}^{ab}$ can be treated as matrices, denoted as $A$, $B$, $C$, respectively. Product of matrices corresponds to convolution with respect to $t$ and sum over indices $a,b,\cdots$ and $\alpha,\beta,\cdots$.

Accordingly, $i S_{eff}$ has the expression
\begin{align}
i S_{eff} =&+ \frac{N}{2}\ln \det A
- \frac{N }{2} \frac{J^2}{4} i^q \iint  t_{ab} (G^{ab}_{\alpha\beta} )^q    \notag\\
&   \pm \frac{N}{2}\mathrm{Tr}[BC]    + N\frac{\mu}{2}\iint t_{ab} D^{ab}_{\alpha\beta} G^{ab}_{\alpha\beta} .
\end{align}
The sign ``$\pm$" before $\mathrm{Tr}[BC]$ depends on the symmetry of $G$. In the current case, it should be ``$-$" resulting from 
\begin{align}
G^{ab}_{\alpha\beta}(t,t')
&= \sum_i\mathrm{Tr}[\mathcal{T}\rho\chi^a_{i,\alpha}(t)\chi^b_{i,\beta}(t')] \notag \\*
&= -\sum_i\mathrm{Tr}[\mathcal{T}\rho\chi^b_{i,\beta}(t')\chi^a_{i,\alpha}(t)] \notag \\*
&= -G^{ba}_{\beta\alpha}(t',t) .
\end{align}
However, in the study of the original SYK model, the commonly used Wightman function instead satisfies 
\begin{align}
G^{ab}_{\alpha\beta}(t,t')
&= \sum_i\mathrm{Tr}[\mathcal{T}\rho^{1/2}\chi^a_{i,\alpha}(t)\rho^{1/2}\chi^b_{i,\beta}(t')] \notag \\*
&= \sum_i\mathrm{Tr}[\mathcal{T}\rho^{1/2}\chi^b_{i,\beta}(t')\rho^{1/2}\chi^a_{i,\alpha}(t)] \notag \\*
&= G^{ba}_{\beta\alpha}(t',t) .
\end{align}
Here, $\mathcal{T}$ denotes time-ordered operator. 

The vanishing of $iS_{eff}^{(1)}$ corresponds to the saddle-point (SD) equation 
\begin{align}
i\delta = A^T  G = -A G .
\end{align}

The second-order $iS_{eff}^{(2)}$ is given by 
\begin{align}
\frac{2}{N}iS_{eff}^{(2)}
= & -\frac{1}{2}i^q (q-1)J^2 \iint t_{ab}(G^{ab}_{\alpha\beta})^{q-2}(\delta G^{ab}_{\alpha\beta})^2 \notag \\*
  & -\frac{1}{2}\mathrm{Tr}[(A^{-1}\delta A)^2] -\mathrm{Tr}[\delta B\delta C] \notag \\*
= & -\frac{1}{2}i^q (q-1)J^2 \iint t_{ab}(G^{ab}_{\alpha\beta})^{q-2}(\delta G^{ab}_{\alpha\beta})^2 \notag \\*
  & -\frac{1}{2}\mathrm{Tr}[(A^{-1}\delta A+\delta B A)^2] \notag \\*
  & +\frac{1}{2}\mathrm{Tr}[(\delta B A)^2] ,
\end{align}
since $\delta A = \delta C = i t_{ab} \delta \Sigma^{ab}_{\alpha\beta}$. 

After integrating out the field $\delta \Sigma^{ab}_{\alpha\beta}$, i.e., $\int D\delta\Sigma ~e^{iS^{(2)}}$, we obtain  
\begin{align}
\frac{2}{N}iS_{eff}^{(2)}
= & -(q-1)J^2i^q\iint t_{ab}(G^{ab}_{\alpha\beta})^{q-2}(\delta G^{ab}_{\alpha\beta})^2 \notag \\*
& -\frac{1}{2}\mathrm{Tr}[\delta G G^{-1}\delta G G^{-1}] .
\end{align}
The two remaining terms on the RHS have diagrammatic representations as in Fig. \ref{fig:iS2_diagram}. They give rise to the leading $1/N$ correction in OTOC as 
\begin{align}
\frac{1}{\mathcal{N}}\int D\delta G ~\delta G \delta G e^{iS^{(2)}} = \frac{2}{N}F_0 * (\mathbb{I} - K)^{-1} . 
\end{align}
after using $\frac{1}{\sqrt{2\pi \sigma}} \int x^2 e^{-\frac{x^2}{2\sigma}} dx = \sigma$, where 
\begin{align}
F_0 =& G^{ac}_{\alpha\gamma}(t_1,t_3) G^{bd}_{\beta\delta}(t_2,t_4) ,  \\
K =& -(q-1)J^2 i^q t_{ab} G^{ac}_{\alpha\gamma}(t_1,t_3) G^{bd}_{\beta\delta}(t_2,t_4) (G^{cd}_{\gamma\delta}(t_3,t_4) )^2 .
\end{align}
This expression of $K$ leads to the kernel \cite{Maldacena2016}
\begin{align}
K^R =& (q-1)J^2  G^{R}(t_1,t_3) G^{R}(t_2,t_4) (G^{W}(t_3,t_4) )^2 .
\end{align}
However, in this work, the non-Markovian property requires the selection of regularization giving $G^W(t_3,t_4) = i G^<(t_3,t_4)$.

\end{document}